\documentclass[%
reprint,
superscriptaddress,
footinbib,
amsmath,amssymb,
aps,
prl,
preprintnumbers
]{revtex4-2}

\usepackage{aas_macros}
\usepackage{graphicx}%
\graphicspath{{./}{figures/}}
\usepackage{dcolumn}%
\usepackage{bm}%
\usepackage[usenames,dvipsnames]{xcolor}
\usepackage{hyperref}%
\usepackage{orcidlink}%
\hypersetup{
	colorlinks=true,
	citecolor=NavyBlue,
	linkcolor=NavyBlue,
	urlcolor=NavyBlue,
}

\usepackage{epsfig}
\usepackage{url}
\usepackage{latexsym}
\usepackage{epsfig}
\usepackage{amsmath}
\usepackage{amssymb}
\usepackage{wasysym}
\usepackage{graphicx}
\usepackage{verbatim}
\usepackage{enumerate,mdwlist}%
\usepackage[titletoc]{appendix}
\usepackage{amsfonts}
\usepackage{mathrsfs}
\usepackage{pgfplots}
\usepackage[export]{adjustbox}
\usepackage{bbold}

\newcommand{\lettersection}[1]{\textbf{\emph{#1}}.---}
\newcommand{\rs}{r_{*}}
\newcommand{\diff}{{\rm d}}
\newcommand{\GSNCode}{\texttt{GeneralizedSasakiNakamura.jl}}
\newcommand{\SM}{Supplemental Material}

\newcommand{\e}{\mathrm{e}}

\usepackage[acronym]{glossaries}
\newacronym{SN}{SN}{Sasaki--Nakamura}
\newacronym{BH}{BH}{black hole}
\newacronym{LR}{LR}{light ring}
\newacronym{ITP}{ITP}{inspiral-transition-to-plunge}
\newacronym{ISCO}{ISCO}{innermost stable circular orbit}
\newacronym{ISSO}{ISSO}{innermost stable spherical orbit}
\newacronym{IBP}{IBP}{integration by parts}
\newacronym{SWSH}{SWSH}{spin-weighted spheroidal harmonic}
\newacronym{BL}{BL}{Boyer--Lindquist}
\newacronym{QNM}{QNM}{quasinormal mode}
\newacronym{NR}{NR}{numerical relativity}

\makeatletter
\newcommand*{\glsplainhyperlink}[2]{%
  \colorlet{currenttext}{.}%
  \colorlet{currentlink}{\@linkcolor}%
  \hypersetup{linkcolor=currenttext}%
  \hyperlink{#1}{#2}%
  \hypersetup{linkcolor=currentlink}%
}
\let\@glslink\glsplainhyperlink
\makeatother

\begin{document}
\preprint{RESCEU-37/26}

\title{Ringdown Universality of Generic Plunges}
\author{Yucheng Yin\,\orcidlink{0009-0000-1715-731X}}
\email{yyin@caltech.edu}
\affiliation{Leinweber Forum for Theoretical Physics, California Institute of Technology, Pasadena, CA 91125, USA}
\affiliation{TAPIR, Walter Burke Institute for Theoretical Physics, California Institute of Technology, Pasadena, CA 91125, USA}
\author{Rico K. L. Lo\,\orcidlink{0000-0003-1561-6716}}
\affiliation{Institute for Cosmic Ray Research, The University of Tokyo, Chiba 277-8582, Japan}
\author{Daiki Watarai\,\orcidlink{0009-0002-7569-5823}}
\affiliation{TAPIR, Walter Burke Institute for Theoretical Physics, California Institute of Technology, Pasadena, CA 91125, USA}
\affiliation{Research Center for the Early Universe (RESCEU), Graduate School of Science, The University of Tokyo, Tokyo 113-0033, Japan}
\author{Yanbei Chen\,\orcidlink{0000-0002-9730-9463}}
\affiliation{TAPIR, Walter Burke Institute for Theoretical Physics, California Institute of Technology, Pasadena, CA 91125, USA}

\date{\today}%

\begin{abstract}
We compute the ringdowns of generic plunges, in which a small body falls into a Kerr black hole from an eccentric and inclined orbit. Although the plunge waveforms differ markedly, the ensuing ringdowns exhibit a similar hierarchy of damped \glspl{QNM}, which we term ringdown universality. We find that eccentricity barely changes this hierarchy and preserves the universality, whereas inclination enhances the overtones and mirror modes and thereby breaks it. Nonetheless, the principal axis of the radiation precesses at a universal rate determined by the \gls{QNM} frequencies. These results reveal how the orbital dynamics before merger shape the ringdown, which is important for ringdown modeling and black hole spectroscopy.
\end{abstract}

\maketitle

\lettersection{Introduction} The ringdown of a perturbed Kerr \gls{BH} is a superposition of \glspl{QNM}, whose frequencies depend only on the mass $M$ and spin $a$ of the \gls{BH}~\cite{Detweiler:1980gk,Dreyer:2003bv,Berti:2025hly}. This property underlies \gls{BH} spectroscopy, which measures the remnant mass and spin from the ringdown of binary \gls{BH} mergers~\cite{LIGOScientific:2016lio,Isi:2019aib,Siegel:2023lxl,LIGOScientific:2025wao}. Tests of gravity also need the amplitude of each mode, which depends on how the \gls{BH} is perturbed~\cite{Leaver:1986gd,Sun:1988tz,Berti:2006wq,Zhang:2013ksa,DeAmicis:2025xuh,DellaRocca:2025zbe}.

For quasicircular, nonprecessing mergers, the \gls{QNM} amplitudes vary smoothly with the mass ratio and spins, and the fundamental mode dominates~\cite{Berti:2007fi,London:2014cma,MaganaZertuche:2024ajz,Watarai:2026note}. Eccentricity~\cite{Carullo:2023kvj,Carullo:2024smg} and especially precession~\cite{OShaughnessy:2012iol,Finch:2021iip,Hamilton:2023znn,Siegel:2023lxl,Zhu:2023fnf} can break this simple picture. It is therefore important to understand how the orbital dynamics before merger shape the excitation of individual \glspl{QNM}.

To study the dynamical excitation of \glspl{QNM}, we compute the waveforms of a small body plunging into a Kerr \gls{BH} in the extreme mass-ratio limit, where orbital inclination plays a role analogous to precession. In this limit, \gls{BH} perturbation theory allows us to compute both the full waveform and the \gls{QNM} amplitudes semi-analytically, at a much lower cost than \gls{NR}. We can thus identify the key physical effects in the \gls{QNM} excitation and provide guidance for \gls{NR} studies of comparable-mass binaries~\cite{Islam:2022laz,Kuchler:2025hwx}. 

The excitation of each \gls{QNM} combines an excitation factor of the \gls{BH}, which is independent of the source~\cite{Berti:2007fi,Oshita:2021iyn}, with a trajectory-related factor that encodes the information of the perturber. This factor has been studied mostly for plunges from the \gls{ISCO}~\cite{Ori:2000zn,Mino:2008at,Hadar:2009ip,Taracchini:2014zpa,Watarai:2024huy,DellaRocca:2025zbe,Su:2026gmp,Weller:2026wjh}. Recent studies also considered inclined plunges from the \gls{ISSO}~\cite{Hughes:2019zmt,Lim:2019xrb,Lim:2022veo,Nagni:2025cdw} and to equatorial eccentric plunges~\cite{Becker:2025zzw,Faggioli:2026alx,Albanesi:2026qtx}, with waveforms computed by time-domain solvers~\cite{Sundararajan:2008zm,Harms:2014dqa}. Generic transition trajectories with both eccentricity and inclination have been constructed~\cite{Sundararajan:2008bw}, but the \gls{QNM} excitation of such plunges has not been studied, partly because time-domain computations remain expensive.

In a companion paper~\cite{CompanionPaper}, we developed a new method to construct the \gls{ITP} trajectory of generic orbits and to compute the waveform with a frequency-domain solver~\cite{Lo:2023fvv,Yin:2025kls,Lo:2025njp,Lo:2025lpo}. Computing a single $(\ell,m)$ mode with a precision of $10^{-12}$ takes about $30$ seconds on one CPU core, which is much faster than previous time-domain calculations. The trajectory and waveform calculations are implemented in the public package \texttt{GenericITP.jl}~\cite{GenericITP}. This enables a systematic study of how the orbital configuration affects the ringdown.

\begin{figure*}[htpb!]
    \centering
    \includegraphics[width=\textwidth]{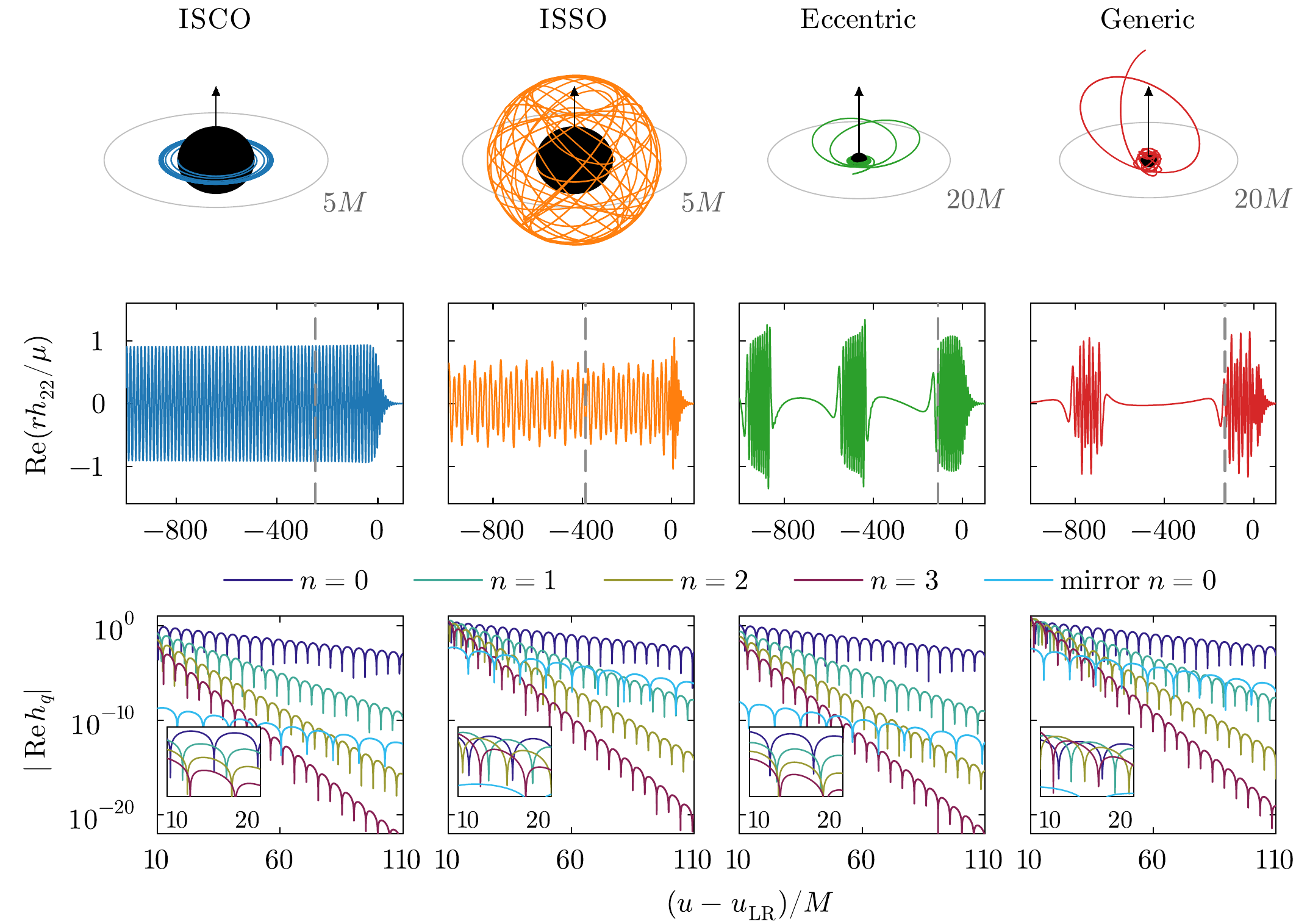}
    \caption{The four fiducial plunges. Top: trajectories. Gray circles serve as a reference of scales. Middle: ${\rm Re}(rh_{22}/\mu)$ of the $\ell=m=2$ waveforms observed at $(\theta,\varphi)=(\pi/6,0)$, with the separatrix crossing marked by gray dashed lines. Bottom: $|{\rm Re}\,h_q|$, without angular factors, of the $(2,2,n,+)$ modes with $n=0$--$3$ and the $(2,2,0,-)$ mode. Insets zoom into $10M\leq u-u_{\rm LR}\leq20M$.}
    \label{fig:PlungeWaveforms}
\end{figure*}

In this \textit{Letter}, we study the \gls{QNM} excitation of generic plunges and compute the \gls{QNM} amplitudes directly from the poles of the Green's function. In particular, we focus on how eccentric and inclined orbits affect the \gls{QNM} excitation. We find that an eccentric orbit barely changes the mixture of modes, so the \gls{QNM} excitation is nearly universal. This agrees with the post-peak waveform universality of comparable-mass, quasicircular, and nonprecessing mergers~\cite{Watarai:2026note}, which is consistent with a similar universality across mass ratios. An inclined orbit, in contrast, excites the overtones and the mirror modes much more strongly and breaks the universality.

Even so, a hidden universality remains in the precession of the principal axis of the radiation~\cite{OShaughnessy:2011pmr,OShaughnessy:2012iol}. Regardless of the inclination, the radiation axis precesses in a universal way, at a rate determined by combinations of the \gls{QNM} frequencies. This universality could simplify the modeling of the ringdown from precessing binaries. We use geometric units $G=c=1$ throughout. The plunge orbital eccentricity $e$ and inclination $x=\cos\iota$ are defined on the separatrix~\cite{CompanionPaper}.

\begin{figure*}[htpb!]
    \centering
    \includegraphics[width=\textwidth]{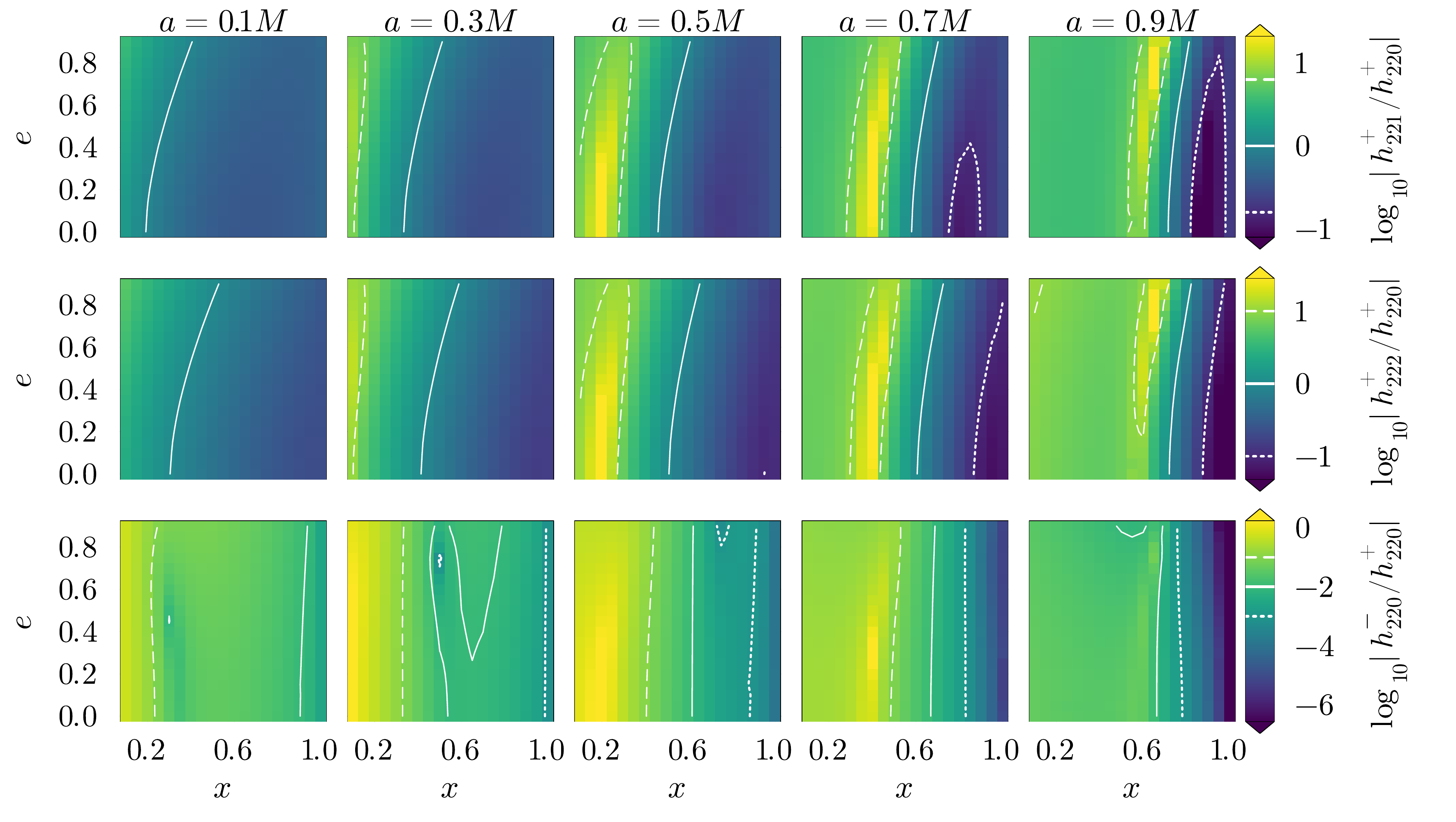}
    \caption{Amplitudes of the first overtone (top), the second overtone (middle), and the mirror mode (bottom) relative to the fundamental $(2,2,0,+)$ mode at $u=u_{\rm LR}+10M$, shown as $\log_{10}$ ratios as functions of eccentricity $0\leq e\leq0.9$ and inclination $0.1\leq x\leq1$ (prograde) for $a=0.1M$, $0.3M$, $0.5M$, $0.7M$, and $0.9M$. White dashed, solid, and dotted lines mark the contours $0.8$, $0$, and $-0.8$ (top), $1$, $0$, and $-1$ (middle), and $-1$, $-2$, and $-3$ (bottom).}
    \label{fig:QNMHeatmap}
\end{figure*}

\lettersection{Ringdown of generic plunges}
We consider a point particle that follows an \gls{ITP} trajectory and plunges into a Kerr \gls{BH} of mass $M$ and spin $a$. Using the method developed in the companion paper~\cite{CompanionPaper}, we compute four fiducial plunges with $a=0.9M$ and mass ratio $\mu/M=10^{-5}$. They cover the \gls{ISCO}, the \gls{ISSO} with $x=0.5$, the equatorial eccentric orbit with $e=0.85$, and the generic orbit with $(e,x)=(0.85,0.5)$.\footnote{The fiducial plunges have mass ratio $\mu/M=10^{-5}$. The eccentric and generic plunges use the plunge parameters $(U_a,\chi_a)=(0.2,\pi/3)$ and $(0.2,\pi/2)$ of Ref.~\cite{CompanionPaper}, respectively, and are computed with \texttt{GenericITP.jl}.} The trajectories include a sufficiently long inspiral and a smooth turn-on window, so that both the \gls{QNM} part of the ringdown and the late-time tail are modeled accurately~\cite{CompanionPaper}. An abrupt start of the source would produce an artificial tail that contaminates the late-time signal~\cite{CompanionTail}.

Since the waveform is constructed directly from the trajectory, we know the retarded time $u_{\rm LR}$ at which the particle crosses the \gls{LR}. We use $u_{\rm LR}$ as the reference time and focus on the waveform at $u>u_{\rm LR}$. The ringdown waveform can be written as a sum of \glspl{QNM}, and the two polarizations $h_+$ and $h_\times$ of the waveform at infinity take the form
\begin{equation}\label{eq:qnm_fit}
    h_+^{\rm QNM}-ih_\times^{\rm QNM}=\frac{\mu}{r}\sum_{q}\mathcal{C}_q\, {}_{-2}S_{\ell m}^{a\omega_q}(\theta) \e^{-i\omega_q u+im\varphi},
\end{equation}
where $q=(\ell,m,n,\pm)$ runs over the harmonic indices $(\ell,m)$, the overtone index $n$, and the regular ($+$) and mirror ($-$) modes. For a given $q$, the \gls{QNM} frequency $\omega_q$ depends only on $M$ and $a$. The orbital information is encoded in the amplitudes $\mathcal{C}_q$, which can be computed directly with the residue theorem~\cite{Zhang:2013ksa,DellaRocca:2025zbe},
\begin{equation}\label{eq:qnm_pole_amplitude}
    \mathcal{C}_q=\frac{2\pi\,\mathcal{I}^{\rm FP}_{\ell m}(\omega_q)}{\omega_q^3\alpha_q},\qquad\alpha_q=\left.\frac{\diff B_{\rm T}^{\rm inc}}{\diff\omega}\right|_{\omega_q}.
\end{equation}
Here $\mathcal{I}^{\rm FP}_{\ell m}$ is the \textit{finite part} of the source integral, and $\alpha_q$ is the frequency derivative of the incidence amplitude $B^{\rm inc}_{\rm T}$ of the radial Teukolsky ``in'' basis. We derive these equations and the scheme to compute $\mathcal{I}^{\rm FP}_{\ell m}$ in the \SM~\cite{SupplementalMaterial} (see also Refs.~\cite{Andersson:1996cm,Detweiler:1979xr,MaganaZertuche:2025bua,Mino:2003yg} therein).

Figure~\ref{fig:PlungeWaveforms} shows the trajectories, the corresponding $\ell=m=2$ waveforms, and individual \gls{QNM} contributions for the four fiducial plunges. The variety of waveform shapes comes from the dynamics during the \gls{ITP}, which varies from orbit to orbit. After the \gls{LR} crossing, this variety disappears and all four waveforms ring down in a similar way. This similarity suggests a universal feature of the \gls{QNM} excitation, which we quantify below.

\begin{figure*}[htbp!]
    \centering
    \includegraphics[width=\textwidth]{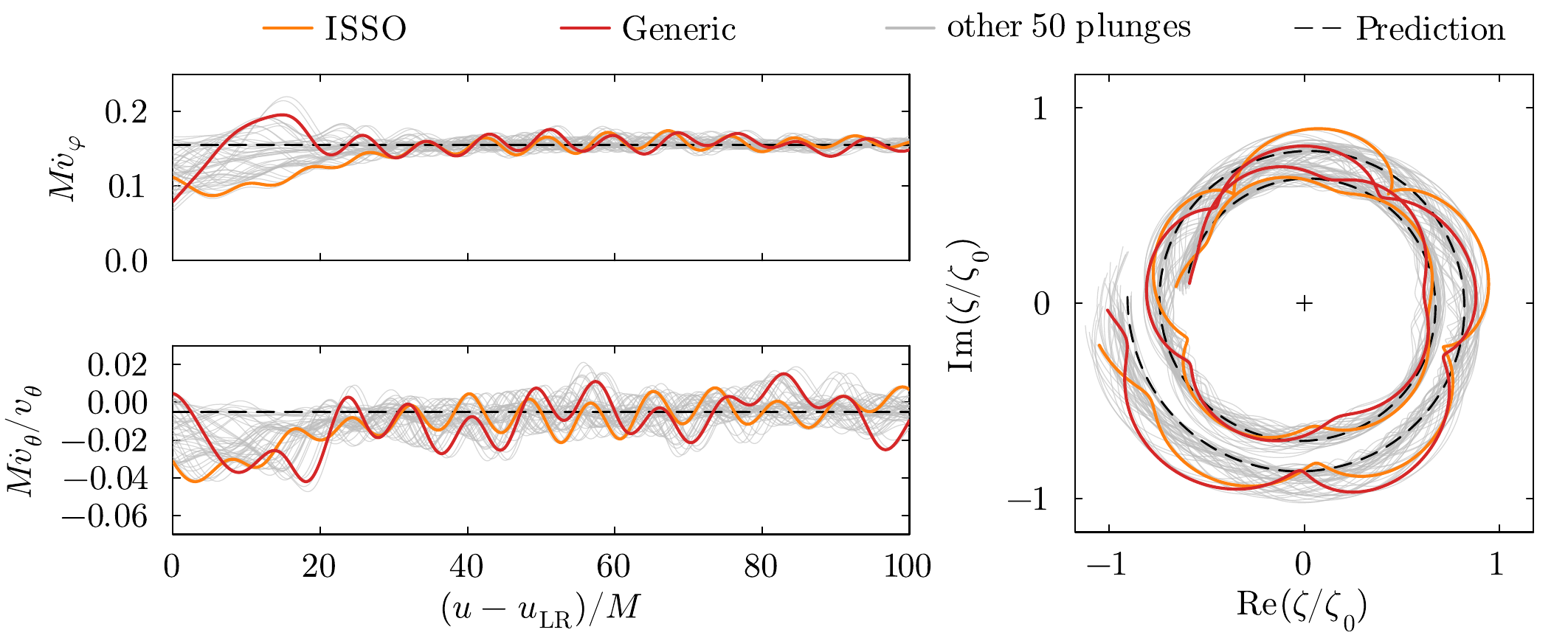}
    \caption{Radiation axis for the fiducial \acrshort{ISSO} (orange) and generic (red) plunges at $a=0.9M$ and 50 other plunges with $0.5\leq x\leq0.9$ and $0\leq e\leq0.9$ (gray). Left: $\dot{v}_\varphi$ and $\dot{v}_\theta/v_\theta$. Right: $\zeta/\zeta_0$ for $u-u_{\rm LR}\geq20M$. Dashed lines show the predictions of Eqs.~\eqref{eq:axis_precession}--\eqref{eq:axis_projection}.}
    \label{fig:RadiationAxis}
\end{figure*}

\lettersection{Universality of \gls{QNM} excitation} To examine the \gls{QNM} excitation, we decompose each ringdown into individual modes $h_q=\mathcal{C}_q \e^{-i\omega_qu}$, shown in the bottom panels of Fig.~\ref{fig:PlungeWaveforms}. In the \gls{ISCO} plunge, the mode envelopes are well separated from $u=u_{\rm LR}+10M$ on, and the regular fundamental \gls{QNM} dominates. We choose this time because the \glspl{QNM} already describe the waveform accurately from then on~\cite{Kuntz:2026crc,DeAmicis:2026wqd}, as we verify in the \SM\ by fitting the full waveforms of the four fiducial plunges. Eccentricity preserves this hierarchy as long as the orbit stays in the equatorial plane. Inclination, in contrast, excites the overtones and the mirror mode much more strongly, so that the \glspl{QNM} of the \gls{ISSO} and generic plunges have comparable amplitudes at early times.

The \gls{ISCO} plunge corresponds to quasicircular binaries with aligned spins in the extreme mass-ratio limit. For such binaries, the post-peak waveform is nearly universal at a given remnant spin~\cite{Watarai:2026note}. The dominance of the regular fundamental \gls{QNM} may largely account for this universality, since the frequency and decay of that mode depend only on the remnant mass and spin. 

We now quantify how eccentricity and inclination change the \gls{QNM} excitation. We compute $\mathcal{C}_q$ with Eq.~\eqref{eq:qnm_pole_amplitude} for plunges on a uniform $19\times19$ grid in $0\leq e\leq0.9$ and $0.1\leq x\leq1$, and write $h_{\ell mn}^\pm$ for $h_q$ with $q=(\ell,m,n,\pm)$. Figure~\ref{fig:QNMHeatmap} shows the amplitudes of the first two overtones and the mirror mode relative to that of the fundamental mode at $u=u_{\rm LR}+10M$ as functions of eccentricity $e$ and inclination $x$ for five \gls{BH} spins. Overall, the amplitude ratios vary strongly with $x$ but depend only weakly on $e$. A possible interpretation is that the \glspl{QNM} are excited mainly by the plunge dynamics, between the separatrix crossing and the \gls{LR} crossing. In Fig.~\ref{fig:PlungeWaveforms}, this part of the \gls{ISCO} and eccentric waveforms is a short chirp driven by the azimuthal motion, without modulation from the polar motion.
    
Inclination breaks the universality by adding the polar modulation, which excites the overtones and the mirror modes. Compared with equatorial orbits, the three ratios become larger by up to several orders of magnitude at small $x$. On the solid contours of the top two rows, an overtone is as strong as the fundamental mode, and on the solid contour of the bottom row, the mirror mode reaches $1\%$ of it. At high spins, the overtones dominate in a band of inclinations inside the dashed contours, near $x=0.2$ at $a=0.5M$, near $x=0.4$ at $a=0.7M$, and near $x=0.6$ at $a=0.9M$, where the fundamental mode is only weakly excited. At smaller $x$, the overtone ratios decrease again. This band suggests a resonant interplay between the polar motion of the plunging body and the \gls{BH} spin, which suppresses the fundamental mode. A similar mechanism might also contribute to the strong subdominant modes reported in the ringdowns of GW190521 and GW231123~\cite{Siegel:2023lxl,Wang:2025rvn,Siegel:2025xgb}. We leave this connection to future work.
    
Inclination also affects the relative excitation of different $(\ell,m)$ harmonics, which has been studied in Refs.~\cite{Hughes:2019zmt,Lim:2019xrb}. Here we focus on the overtones within a single harmonic, which can dominate the signal near the peak~\cite{Giesler:2019uxc}. Our results show that their relative excitation depends strongly on the plunge dynamics. This makes the overtones and mirror modes even more important for modeling the ringdown of inclined plunges, and likely of comparable-mass precessing binary \gls{BH} mergers~\cite{Dhani:2020nik}.

\lettersection{Universal precession rate of the radiation axis}
Although inclination breaks the universality of the ringdown waveform, another universality remains in the precession of the radiation axis~\cite{OShaughnessy:2011pmr,OShaughnessy:2012iol}. At each time $u$, this axis $\bm{v}(u)$ is the eigenvector with the largest eigenvalue of the symmetric angular momentum projection tensor
\begin{equation}\label{eq:radiation_axis}
    \left\langle \hat{L}_{(a}\hat{L}_{b)}\right\rangle(u)=\frac{\bm{h}^\dagger(u)\left(\hat{L}_a\hat{L}_b+\hat{L}_b\hat{L}_a\right)\bm{h}(u)}{2\bm{h}^\dagger(u)\bm{h}(u)},
\end{equation}
where $\bm{h}=(h_{22},h_{21},h_{20},h_{2,-1},h_{2,-2})^T$ and $\hat{L}_{x,y,z}$ are the matrix representations of the angular momentum operators. We choose the spin axis of the \gls{BH} as the $z$-axis and denote the polar and azimuthal angles of $\bm{v}$ by $v_\theta$ and $v_\varphi$. For equatorial orbits, the system is invariant under reflection $\theta\to\pi-\theta$, implying $h_{\ell m}=(-1)^\ell \bar{h}_{\ell,-m}$ and $\langle \hat{L}_{(x}\hat{L}_{z)}\rangle=\langle \hat{L}_{(y}\hat{L}_{z)}\rangle=0$. The $z$-axis is then an eigenvector, and since the $|m|=2$ modes dominate, it is the radiation axis.

For nonequatorial orbits, this symmetry is broken and the axis tilts. In the ringdown and for a small tilt, its evolution is governed by the dominant modes $h_{220}^+$ and $h_{210}^+$. The ratio $h_{210}^+/h_{220}^+$ starts from a plunge-dependent value but then evolves as $\e^{i(\omega_{220}^+-\omega_{210}^+)u}$. The axis therefore precesses and its tilt changes as
\begin{align}
    \dot{v}_\varphi&\simeq{\rm Re}(\omega_{220}^+-\omega_{210}^+),\label{eq:axis_precession}\\
    \frac{\dot{v}_\theta}{v_\theta}&\simeq{\rm Im}(\omega_{210}^+-\omega_{220}^+).\label{eq:axis_tilt_decay}
\end{align}
The precession rate is the Zeeman-like splitting between the $m=2$ and $m=1$ modes caused by the spin of the \gls{BH}~\cite{Pani:2012bp}, and it vanishes in the $a\to 0$ limit. This precession has been found in \gls{NR} simulations and is incorporated in ringdown models of precessing binaries~\cite{OShaughnessy:2012iol,Hamilton:2023znn,Estelles:2021gvs}. These studies relate Eqs.~\eqref{eq:axis_precession} and \eqref{eq:axis_tilt_decay} to the \gls{QNM} frequencies through a geometric picture~\cite{Yang:2012he}, with the \gls{QNM} amplitudes left free or fitted to simulations. Here the \gls{QNM} amplitudes are computed from first principles through Eq.~\eqref{eq:qnm_pole_amplitude}, which allows us to perform a systematic study over different plunge orbits.

The initial tilt and phase of the axis differ between plunges. To compare them, we project $\bm{v}$ onto the equatorial plane as $\zeta(u)=v_x+iv_y$. Equations~\eqref{eq:axis_precession} and~\eqref{eq:axis_tilt_decay} then combine into
\begin{equation}\label{eq:axis_projection}
    \zeta(u)\simeq\zeta_0\,\e^{i(\omega_{220}^+-\omega_{210}^+)(u-u_{\rm LR})},
\end{equation}
where the complex constant $\zeta_0$ depends on the plunge trajectory
and is expressed through the \gls{QNM} amplitudes in the \SM. Its modulus scales with the orbital inclination $\iota=\arccos x$ as $|\zeta_0|\simeq k(a)\sin\iota$. At $a=0$, an inclined orbit is a rotated equatorial orbit, so that $k=1$ exactly. At $a=0.9M$, the median of $|\zeta_0|/\sin\iota$ over our plunges gives $k\simeq0.42$.

Figure~\ref{fig:RadiationAxis} shows the results for the fiducial \gls{ISSO} and generic plunges and for 50 other plunges at $a=0.9M$, spread over $0\leq e\leq0.9$ and $0.5\leq x\leq0.9$. The axis follows from Eq.~\eqref{eq:radiation_axis} with the full $\ell=2$ waveform~\cite{Berti:2014fga}. The predicted precession depends only on the frequencies of the excited \glspl{QNM}. The left panel compares the numerical precession and tilt rates with the predictions of Eqs.~\eqref{eq:axis_precession} and \eqref{eq:axis_tilt_decay}, and the right panel shows $\zeta/\zeta_0$ with the prediction given by Eq.~\eqref{eq:axis_projection}.

All plunges follow this spiral, which is the leading behavior determined only by the \gls{QNM} frequencies. Around it, the axis shows subleading ``flower''-shaped oscillations. These come from products of regular and mirror modes, such as $h_{210}^+$ and $h_{2,-1,0}^-$, which oscillate at the sum of the two mode frequencies. Once the plunge-dependent $\zeta_0$ is divided out, the radiation axis of every plunge with the same spin precesses at the same mean rate. In the \SM, we write the tensor of Eq.~\eqref{eq:radiation_axis} in terms of the mode amplitudes and solve its eigenvalue problem perturbatively for a small tilt. This gives Eqs.~\eqref{eq:axis_precession}--\eqref{eq:axis_projection} at leading order and the frequencies of the main ``flower'' oscillations at subleading orders.

\lettersection{Conclusion}
We have shown that the \gls{QNM} excitation of a Kerr \gls{BH} depends differently on the eccentricity and the inclination of the plunge. Although the plunge waveforms differ markedly, the ensuing ringdowns share a similar hierarchy of \glspl{QNM}. Eccentricity changes the inspiral and the transition to plunge, but it leaves this hierarchy nearly unchanged, so the ringdown of equatorial plunges remains universal. Inclination, the extreme mass-ratio counterpart of precession, shifts the excitation toward the overtones and mirror modes and breaks this universality. Another universality nevertheless exists in the radiation axis, whose precession rate depends only on the \gls{QNM} spectrum.

For extreme mass-ratio mergers, our calculations thus reveal two universal features. The \gls{QNM} excitation is universal for equatorial plunges with eccentricities up to $e=0.9$, and the precession of the radiation axis is universal also for inclined plunges. For comparable-mass mergers, \gls{NR} waveforms show a nearly universal post-peak waveform for quasicircular, nonprecessing binaries~\cite{Watarai:2026note}, and the same precession of the radiation axis for precessing binaries~\cite{OShaughnessy:2012iol}. Together, these results show that the ringdown has common features across binary \gls{BH} mergers, from extreme mass ratios to comparable masses. This implies that ringdown models of precessing binaries should include overtones and mirror modes from the outset. The precession of the radiation axis provides a complementary observable, whose rate is largely determined by the remnant alone. 

Several extensions of this work are natural. The same framework applies directly to higher harmonics and to retrograde plunges. A finer scan over the plunge parameters, including the orbital phases at the plunge, would map the \gls{QNM} excitation across the full space of generic plunges. The amplitudes obtained from the poles of the Green's function also provide precise references for ringdown fits, including the treatment of the tail. Finally, higher-order self-force corrections to the trajectories and waveforms and a direct comparison with \gls{NR} simulations of precessing binaries would test how far these universal features persist toward comparable masses.

\hfill\begin{acknowledgments}
\emph{Acknowledgments}.---Y.Y. acknowledges support from the Leinweber Graduate Fellowship at Caltech and the use of Anthropic's Claude (Opus 5.5 and Fable 5.2) to assist with parts of the numerical analysis and code development.
R.~K.~L.~L.~acknowledges support from the Ministry of Education, Culture, Sports, Science and Technology and the Japan Society for the Promotion of Science.
D.W. is supported by the Japan Society for the Promotion of Science through the Overseas Research Fellowships program.
We thank Andrew Laeuger and Colin Weller for helpful discussions.
The computations presented here were conducted in the Resnick High Performance Computing Center, a facility supported by Resnick Sustainability Institute at the California Institute of Technology.
\end{acknowledgments}

\bibliography{BHPT_arxiv}%

\begin{thebibliography}{68}%
\makeatletter
\providecommand \@ifxundefined [1]{%
 \@ifx{#1\undefined}
}%
\providecommand \@ifnum [1]{%
 \ifnum #1\expandafter \@firstoftwo
 \else \expandafter \@secondoftwo
 \fi
}%
\providecommand \@ifx [1]{%
 \ifx #1\expandafter \@firstoftwo
 \else \expandafter \@secondoftwo
 \fi
}%
\providecommand \natexlab [1]{#1}%
\providecommand \enquote  [1]{``#1''}%
\providecommand \bibnamefont  [1]{#1}%
\providecommand \bibfnamefont [1]{#1}%
\providecommand \citenamefont [1]{#1}%
\providecommand \href@noop [0]{\@secondoftwo}%
\providecommand \href [0]{\begingroup \@sanitize@url \@href}%
\providecommand \@href[1]{\@@startlink{#1}\@@href}%
\providecommand \@@href[1]{\endgroup#1\@@endlink}%
\providecommand \@sanitize@url [0]{\catcode `\\12\catcode `\$12\catcode
  `\&12\catcode `\#12\catcode `\^12\catcode `\_12\catcode `\%12\relax}%
\providecommand \@@startlink[1]{}%
\providecommand \@@endlink[0]{}%
\providecommand \url  [0]{\begingroup\@sanitize@url \@url }%
\providecommand \@url [1]{\endgroup\@href {#1}{\urlprefix }}%
\providecommand \urlprefix  [0]{URL }%
\providecommand \Eprint [0]{\href }%
\providecommand \doibase [0]{https://doi.org/}%
\providecommand \selectlanguage [0]{\@gobble}%
\providecommand \bibinfo  [0]{\@secondoftwo}%
\providecommand \bibfield  [0]{\@secondoftwo}%
\providecommand \translation [1]{[#1]}%
\providecommand \BibitemOpen [0]{}%
\providecommand \bibitemStop [0]{}%
\providecommand \bibitemNoStop [0]{.\EOS\space}%
\providecommand \EOS [0]{\spacefactor3000\relax}%
\providecommand \BibitemShut  [1]{\csname bibitem#1\endcsname}%
\let\auto@bib@innerbib\@empty
%</preamble>
\bibitem [{\citenamefont {Detweiler}(1980)}]{Detweiler:1980gk}%
  \BibitemOpen
  \bibfield  {author} {\bibinfo {author} {\bibfnamefont {S.~L.}\ \bibnamefont
  {Detweiler}},\ }\href {https://doi.org/10.1086/158109} {\bibfield  {journal}
  {\bibinfo  {journal} {Astrophys. J.}\ }\textbf {\bibinfo {volume} {239}},\
  \bibinfo {pages} {292} (\bibinfo {year} {1980})}\BibitemShut {NoStop}%
\bibitem [{\citenamefont {Dreyer}\ \emph {et~al.}(2004)\citenamefont {Dreyer},
  \citenamefont {Kelly}, \citenamefont {Krishnan}, \citenamefont {Finn},
  \citenamefont {Garrison},\ and\ \citenamefont
  {Lopez-Aleman}}]{Dreyer:2003bv}%
  \BibitemOpen
  \bibfield  {author} {\bibinfo {author} {\bibfnamefont {O.}~\bibnamefont
  {Dreyer}}, \bibinfo {author} {\bibfnamefont {B.~J.}\ \bibnamefont {Kelly}},
  \bibinfo {author} {\bibfnamefont {B.}~\bibnamefont {Krishnan}}, \emph
  {et~al.},\ }\href {https://doi.org/10.1088/0264-9381/21/4/003} {\bibfield
  {journal} {\bibinfo  {journal} {Class. Quant. Grav.}\ }\textbf {\bibinfo
  {volume} {21}},\ \bibinfo {pages} {787} (\bibinfo {year} {2004})},\ \Eprint
  {https://arxiv.org/abs/gr-qc/0309007} {arXiv:gr-qc/0309007} \BibitemShut
  {NoStop}%
\bibitem [{\citenamefont {Berti}\ \emph {et~al.}(2026)\citenamefont {Berti}
  \emph {et~al.}}]{Berti:2025hly}%
  \BibitemOpen
  \bibfield  {author} {\bibinfo {author} {\bibfnamefont {E.}~\bibnamefont
  {Berti}} \emph {et~al.},\ }\href {https://doi.org/10.1088/1361-6382/ae59e2}
  {\bibfield  {journal} {\bibinfo  {journal} {Class. Quant. Grav.}\ }\textbf
  {\bibinfo {volume} {43}},\ \bibinfo {pages} {123001} (\bibinfo {year}
  {2026})},\ \Eprint {https://arxiv.org/abs/2505.23895} {arXiv:2505.23895
  [gr-qc]} \BibitemShut {NoStop}%
\bibitem [{\citenamefont {Abbott}\ \emph {et~al.}(2016)\citenamefont {Abbott}
  \emph {et~al.}}]{LIGOScientific:2016lio}%
  \BibitemOpen
  \bibfield  {author} {\bibinfo {author} {\bibfnamefont {B.~P.}\ \bibnamefont
  {Abbott}} \emph {et~al.} (\bibinfo {collaboration} {LIGO Scientific,
  Virgo}),\ }\href {https://doi.org/10.1103/PhysRevLett.116.221101} {\bibfield
  {journal} {\bibinfo  {journal} {Phys. Rev. Lett.}\ }\textbf {\bibinfo
  {volume} {116}},\ \bibinfo {pages} {221101} (\bibinfo {year} {2016})},\
  \bibinfo {note} {[Erratum: Phys.Rev.Lett. 121, 129902 (2018)]},\ \Eprint
  {https://arxiv.org/abs/1602.03841} {arXiv:1602.03841 [gr-qc]} \BibitemShut
  {NoStop}%
\bibitem [{\citenamefont {Isi}\ \emph {et~al.}(2019)\citenamefont {Isi},
  \citenamefont {Giesler}, \citenamefont {Farr}, \citenamefont {Scheel},\ and\
  \citenamefont {Teukolsky}}]{Isi:2019aib}%
  \BibitemOpen
  \bibfield  {author} {\bibinfo {author} {\bibfnamefont {M.}~\bibnamefont
  {Isi}}, \bibinfo {author} {\bibfnamefont {M.}~\bibnamefont {Giesler}},
  \bibinfo {author} {\bibfnamefont {W.~M.}\ \bibnamefont {Farr}}, \emph
  {et~al.},\ }\href {https://doi.org/10.1103/PhysRevLett.123.111102} {\bibfield
   {journal} {\bibinfo  {journal} {Phys. Rev. Lett.}\ }\textbf {\bibinfo
  {volume} {123}},\ \bibinfo {pages} {111102} (\bibinfo {year} {2019})},\
  \Eprint {https://arxiv.org/abs/1905.00869} {arXiv:1905.00869 [gr-qc]}
  \BibitemShut {NoStop}%
\bibitem [{\citenamefont {Siegel}\ \emph {et~al.}(2023)\citenamefont {Siegel},
  \citenamefont {Isi},\ and\ \citenamefont {Farr}}]{Siegel:2023lxl}%
  \BibitemOpen
  \bibfield  {author} {\bibinfo {author} {\bibfnamefont {H.}~\bibnamefont
  {Siegel}}, \bibinfo {author} {\bibfnamefont {M.}~\bibnamefont {Isi}},\ and\
  \bibinfo {author} {\bibfnamefont {W.~M.}\ \bibnamefont {Farr}},\ }\href
  {https://doi.org/10.1103/PhysRevD.108.064008} {\bibfield  {journal} {\bibinfo
   {journal} {Phys. Rev. D}\ }\textbf {\bibinfo {volume} {108}},\ \bibinfo
  {pages} {064008} (\bibinfo {year} {2023})},\ \Eprint
  {https://arxiv.org/abs/2307.11975} {arXiv:2307.11975 [gr-qc]} \BibitemShut
  {NoStop}%
\bibitem [{\citenamefont {Abac}\ \emph {et~al.}(2026)\citenamefont {Abac} \emph
  {et~al.}}]{LIGOScientific:2025wao}%
  \BibitemOpen
  \bibfield  {author} {\bibinfo {author} {\bibfnamefont {A.~G.}\ \bibnamefont
  {Abac}} \emph {et~al.} (\bibinfo {collaboration} {LIGO Scientific, Virgo,
  KAGRA}),\ }\href {https://doi.org/10.1103/6c61-fm1n} {\bibfield  {journal}
  {\bibinfo  {journal} {Phys. Rev. Lett.}\ }\textbf {\bibinfo {volume} {136}},\
  \bibinfo {pages} {041403} (\bibinfo {year} {2026})},\ \Eprint
  {https://arxiv.org/abs/2509.08099} {arXiv:2509.08099 [gr-qc]} \BibitemShut
  {NoStop}%
\bibitem [{\citenamefont {Leaver}(1986)}]{Leaver:1986gd}%
  \BibitemOpen
  \bibfield  {author} {\bibinfo {author} {\bibfnamefont {E.~W.}\ \bibnamefont
  {Leaver}},\ }\href {https://doi.org/10.1103/PhysRevD.34.384} {\bibfield
  {journal} {\bibinfo  {journal} {Phys. Rev. D}\ }\textbf {\bibinfo {volume}
  {34}},\ \bibinfo {pages} {384} (\bibinfo {year} {1986})}\BibitemShut
  {NoStop}%
\bibitem [{\citenamefont {Sun}\ and\ \citenamefont {Price}(1988)}]{Sun:1988tz}%
  \BibitemOpen
  \bibfield  {author} {\bibinfo {author} {\bibfnamefont {Y.}~\bibnamefont
  {Sun}}\ and\ \bibinfo {author} {\bibfnamefont {R.~H.}\ \bibnamefont
  {Price}},\ }\href {https://doi.org/10.1103/PhysRevD.38.1040} {\bibfield
  {journal} {\bibinfo  {journal} {Phys. Rev. D}\ }\textbf {\bibinfo {volume}
  {38}},\ \bibinfo {pages} {1040} (\bibinfo {year} {1988})}\BibitemShut
  {NoStop}%
\bibitem [{\citenamefont {Berti}\ and\ \citenamefont
  {Cardoso}(2006)}]{Berti:2006wq}%
  \BibitemOpen
  \bibfield  {author} {\bibinfo {author} {\bibfnamefont {E.}~\bibnamefont
  {Berti}}\ and\ \bibinfo {author} {\bibfnamefont {V.}~\bibnamefont
  {Cardoso}},\ }\href {https://doi.org/10.1103/PhysRevD.74.104020} {\bibfield
  {journal} {\bibinfo  {journal} {Phys. Rev. D}\ }\textbf {\bibinfo {volume}
  {74}},\ \bibinfo {pages} {104020} (\bibinfo {year} {2006})},\ \Eprint
  {https://arxiv.org/abs/gr-qc/0605118} {arXiv:gr-qc/0605118} \BibitemShut
  {NoStop}%
\bibitem [{\citenamefont {Zhang}\ \emph {et~al.}(2013)\citenamefont {Zhang},
  \citenamefont {Berti},\ and\ \citenamefont {Cardoso}}]{Zhang:2013ksa}%
  \BibitemOpen
  \bibfield  {author} {\bibinfo {author} {\bibfnamefont {Z.}~\bibnamefont
  {Zhang}}, \bibinfo {author} {\bibfnamefont {E.}~\bibnamefont {Berti}},\ and\
  \bibinfo {author} {\bibfnamefont {V.}~\bibnamefont {Cardoso}},\ }\href
  {https://doi.org/10.1103/PhysRevD.88.044018} {\bibfield  {journal} {\bibinfo
  {journal} {Phys. Rev. D}\ }\textbf {\bibinfo {volume} {88}},\ \bibinfo
  {pages} {044018} (\bibinfo {year} {2013})},\ \Eprint
  {https://arxiv.org/abs/1305.4306} {arXiv:1305.4306 [gr-qc]} \BibitemShut
  {NoStop}%
\bibitem [{\citenamefont {De~Amicis}\ \emph
  {et~al.}(2026{\natexlab{a}})\citenamefont {De~Amicis}, \citenamefont
  {Cannizzaro}, \citenamefont {Carullo},\ and\ \citenamefont
  {Sberna}}]{DeAmicis:2025xuh}%
  \BibitemOpen
  \bibfield  {author} {\bibinfo {author} {\bibfnamefont {M.}~\bibnamefont
  {De~Amicis}}, \bibinfo {author} {\bibfnamefont {E.}~\bibnamefont
  {Cannizzaro}}, \bibinfo {author} {\bibfnamefont {G.}~\bibnamefont
  {Carullo}},\ and\ \bibinfo {author} {\bibfnamefont {L.}~\bibnamefont
  {Sberna}},\ }\href {https://doi.org/10.1103/bgjv-lvyd} {\bibfield  {journal}
  {\bibinfo  {journal} {Phys. Rev. D}\ }\textbf {\bibinfo {volume} {113}},\
  \bibinfo {pages} {024048} (\bibinfo {year} {2026}{\natexlab{a}})},\ \Eprint
  {https://arxiv.org/abs/2506.21668} {arXiv:2506.21668 [gr-qc]} \BibitemShut
  {NoStop}%
\bibitem [{\citenamefont {Della~Rocca}\ \emph {et~al.}(2026)\citenamefont
  {Della~Rocca}, \citenamefont {Pezzella}, \citenamefont {Berti}, \citenamefont
  {Gualtieri},\ and\ \citenamefont {Maselli}}]{DellaRocca:2025zbe}%
  \BibitemOpen
  \bibfield  {author} {\bibinfo {author} {\bibfnamefont {M.}~\bibnamefont
  {Della~Rocca}}, \bibinfo {author} {\bibfnamefont {L.}~\bibnamefont
  {Pezzella}}, \bibinfo {author} {\bibfnamefont {E.}~\bibnamefont {Berti}},
  \emph {et~al.},\ }\href {https://doi.org/10.1103/ydp5-ktpn} {\bibfield
  {journal} {\bibinfo  {journal} {Phys. Rev. D}\ }\textbf {\bibinfo {volume}
  {114}},\ \bibinfo {pages} {044036} (\bibinfo {year} {2026})},\ \Eprint
  {https://arxiv.org/abs/2512.07959} {arXiv:2512.07959 [gr-qc]} \BibitemShut
  {NoStop}%
\bibitem [{\citenamefont {Berti}\ \emph {et~al.}(2007)\citenamefont {Berti},
  \citenamefont {Cardoso}, \citenamefont {Gonzalez}, \citenamefont {Sperhake},
  \citenamefont {Hannam}, \citenamefont {Husa},\ and\ \citenamefont
  {Bruegmann}}]{Berti:2007fi}%
  \BibitemOpen
  \bibfield  {author} {\bibinfo {author} {\bibfnamefont {E.}~\bibnamefont
  {Berti}}, \bibinfo {author} {\bibfnamefont {V.}~\bibnamefont {Cardoso}},
  \bibinfo {author} {\bibfnamefont {J.~A.}\ \bibnamefont {Gonzalez}}, \emph
  {et~al.},\ }\href {https://doi.org/10.1103/PhysRevD.76.064034} {\bibfield
  {journal} {\bibinfo  {journal} {Phys. Rev. D}\ }\textbf {\bibinfo {volume}
  {76}},\ \bibinfo {pages} {064034} (\bibinfo {year} {2007})},\ \Eprint
  {https://arxiv.org/abs/gr-qc/0703053} {arXiv:gr-qc/0703053} \BibitemShut
  {NoStop}%
\bibitem [{\citenamefont {London}\ \emph {et~al.}(2014)\citenamefont {London},
  \citenamefont {Shoemaker},\ and\ \citenamefont {Healy}}]{London:2014cma}%
  \BibitemOpen
  \bibfield  {author} {\bibinfo {author} {\bibfnamefont {L.}~\bibnamefont
  {London}}, \bibinfo {author} {\bibfnamefont {D.}~\bibnamefont {Shoemaker}},\
  and\ \bibinfo {author} {\bibfnamefont {J.}~\bibnamefont {Healy}},\ }\href
  {https://doi.org/10.1103/PhysRevD.90.124032} {\bibfield  {journal} {\bibinfo
  {journal} {Phys. Rev. D}\ }\textbf {\bibinfo {volume} {90}},\ \bibinfo
  {pages} {124032} (\bibinfo {year} {2014})},\ \bibinfo {note} {[Erratum:
  Phys.Rev.D 94, 069902 (2016)]},\ \Eprint {https://arxiv.org/abs/1404.3197}
  {arXiv:1404.3197 [gr-qc]} \BibitemShut {NoStop}%
\bibitem [{\citenamefont {Maga{\~n}a~Zertuche}\ \emph
  {et~al.}(2025{\natexlab{a}})\citenamefont {Maga{\~n}a~Zertuche},
  \citenamefont {Stein}, \citenamefont {Mitman}, \citenamefont {Field},
  \citenamefont {Varma}, \citenamefont {Boyle}, \citenamefont {Deppe},
  \citenamefont {Kidder}, \citenamefont {Moxon}, \citenamefont {Pfeiffer},
  \citenamefont {Scheel}, \citenamefont {Nelli}, \citenamefont {Throwe},\ and\
  \citenamefont {Vu}}]{MaganaZertuche:2024ajz}%
  \BibitemOpen
  \bibfield  {author} {\bibinfo {author} {\bibfnamefont {L.}~\bibnamefont
  {Maga{\~n}a~Zertuche}}, \bibinfo {author} {\bibfnamefont {L.~C.}\
  \bibnamefont {Stein}}, \bibinfo {author} {\bibfnamefont {K.}~\bibnamefont
  {Mitman}}, \emph {et~al.},\ }\href {https://doi.org/10.1103/q7sy-g3kl}
  {\bibfield  {journal} {\bibinfo  {journal} {Phys. Rev. D}\ }\textbf {\bibinfo
  {volume} {112}},\ \bibinfo {pages} {024077} (\bibinfo {year}
  {2025}{\natexlab{a}})},\ \Eprint {https://arxiv.org/abs/2408.05300}
  {arXiv:2408.05300 [gr-qc]} \BibitemShut {NoStop}%
\bibitem [{\citenamefont {Watarai}\ \emph {et~al.}(2026)\citenamefont
  {Watarai}, \citenamefont {Laeuger},\ and\ \citenamefont
  {Chen}}]{Watarai:2026note}%
  \BibitemOpen
  \bibfield  {author} {\bibinfo {author} {\bibfnamefont {D.}~\bibnamefont
  {Watarai}}, \bibinfo {author} {\bibfnamefont {A.}~\bibnamefont {Laeuger}},\
  and\ \bibinfo {author} {\bibfnamefont {Y.}~\bibnamefont {Chen}},\ }\href@noop
  {} {\bibinfo {title} {{On the universality of the ringdown: the
  low-dimensional structure of post-peak waveforms from non-precessing binary
  black hole mergers}}} (\bibinfo {year} {2026}),\ \Eprint
  {https://arxiv.org/abs/2612.05446} {arXiv:2612.05446 [gr-qc]} \BibitemShut
  {NoStop}%
\bibitem [{\citenamefont {Carullo}\ \emph {et~al.}(2024)\citenamefont
  {Carullo}, \citenamefont {Albanesi}, \citenamefont {Nagar}, \citenamefont
  {Gamba}, \citenamefont {Bernuzzi}, \citenamefont {Andrade},\ and\
  \citenamefont {Trenado}}]{Carullo:2023kvj}%
  \BibitemOpen
  \bibfield  {author} {\bibinfo {author} {\bibfnamefont {G.}~\bibnamefont
  {Carullo}}, \bibinfo {author} {\bibfnamefont {S.}~\bibnamefont {Albanesi}},
  \bibinfo {author} {\bibfnamefont {A.}~\bibnamefont {Nagar}}, \emph {et~al.},\
  }\href {https://doi.org/10.1103/PhysRevLett.132.101401} {\bibfield  {journal}
  {\bibinfo  {journal} {Phys. Rev. Lett.}\ }\textbf {\bibinfo {volume} {132}},\
  \bibinfo {pages} {101401} (\bibinfo {year} {2024})},\ \Eprint
  {https://arxiv.org/abs/2309.07228} {arXiv:2309.07228 [gr-qc]} \BibitemShut
  {NoStop}%
\bibitem [{\citenamefont {Carullo}(2024)}]{Carullo:2024smg}%
  \BibitemOpen
  \bibfield  {author} {\bibinfo {author} {\bibfnamefont {G.}~\bibnamefont
  {Carullo}},\ }\href {https://doi.org/10.1088/1475-7516/2024/10/061}
  {\bibfield  {journal} {\bibinfo  {journal} {JCAP}\ }\textbf {\bibinfo
  {volume} {2024}}\bibfield  {number} {\bibinfo  {number} { (10)},\ \bibinfo
  {pages} {061}},\ }\Eprint {https://arxiv.org/abs/2406.19442}
  {arXiv:2406.19442 [gr-qc]} \BibitemShut {NoStop}%
\bibitem [{\citenamefont {O'Shaughnessy}\ \emph {et~al.}(2013)\citenamefont
  {O'Shaughnessy}, \citenamefont {London}, \citenamefont {Healy},\ and\
  \citenamefont {Shoemaker}}]{OShaughnessy:2012iol}%
  \BibitemOpen
  \bibfield  {author} {\bibinfo {author} {\bibfnamefont {R.}~\bibnamefont
  {O'Shaughnessy}}, \bibinfo {author} {\bibfnamefont {L.}~\bibnamefont
  {London}}, \bibinfo {author} {\bibfnamefont {J.}~\bibnamefont {Healy}},\ and\
  \bibinfo {author} {\bibfnamefont {D.}~\bibnamefont {Shoemaker}},\ }\href
  {https://doi.org/10.1103/PhysRevD.87.044038} {\bibfield  {journal} {\bibinfo
  {journal} {Phys. Rev. D}\ }\textbf {\bibinfo {volume} {87}},\ \bibinfo
  {pages} {044038} (\bibinfo {year} {2013})},\ \Eprint
  {https://arxiv.org/abs/1209.3712} {arXiv:1209.3712 [gr-qc]} \BibitemShut
  {NoStop}%
\bibitem [{\citenamefont {Finch}\ and\ \citenamefont
  {Moore}(2021)}]{Finch:2021iip}%
  \BibitemOpen
  \bibfield  {author} {\bibinfo {author} {\bibfnamefont {E.}~\bibnamefont
  {Finch}}\ and\ \bibinfo {author} {\bibfnamefont {C.~J.}\ \bibnamefont
  {Moore}},\ }\href {https://doi.org/10.1103/PhysRevD.103.084048} {\bibfield
  {journal} {\bibinfo  {journal} {Phys. Rev. D}\ }\textbf {\bibinfo {volume}
  {103}},\ \bibinfo {pages} {084048} (\bibinfo {year} {2021})},\ \Eprint
  {https://arxiv.org/abs/2102.07794} {arXiv:2102.07794 [gr-qc]} \BibitemShut
  {NoStop}%
\bibitem [{\citenamefont {Hamilton}\ \emph {et~al.}(2023)\citenamefont
  {Hamilton}, \citenamefont {London},\ and\ \citenamefont
  {Hannam}}]{Hamilton:2023znn}%
  \BibitemOpen
  \bibfield  {author} {\bibinfo {author} {\bibfnamefont {E.}~\bibnamefont
  {Hamilton}}, \bibinfo {author} {\bibfnamefont {L.}~\bibnamefont {London}},\
  and\ \bibinfo {author} {\bibfnamefont {M.}~\bibnamefont {Hannam}},\ }\href
  {https://doi.org/10.1103/PhysRevD.107.104035} {\bibfield  {journal} {\bibinfo
   {journal} {Phys. Rev. D}\ }\textbf {\bibinfo {volume} {107}},\ \bibinfo
  {pages} {104035} (\bibinfo {year} {2023})},\ \Eprint
  {https://arxiv.org/abs/2301.06558} {arXiv:2301.06558 [gr-qc]} \BibitemShut
  {NoStop}%
\bibitem [{\citenamefont {Zhu}\ \emph {et~al.}(2025)\citenamefont {Zhu},
  \citenamefont {Siegel}, \citenamefont {Mitman}, \citenamefont {Isi},
  \citenamefont {Farr}, \citenamefont {Boyle}, \citenamefont {Deppe},
  \citenamefont {Kidder}, \citenamefont {Ma}, \citenamefont {Moxon},
  \citenamefont {Nelli}, \citenamefont {Pfeiffer}, \citenamefont {Scheel},
  \citenamefont {Teukolsky}, \citenamefont {Throwe}, \citenamefont {Varma},\
  and\ \citenamefont {Vu}}]{Zhu:2023fnf}%
  \BibitemOpen
  \bibfield  {author} {\bibinfo {author} {\bibfnamefont {H.}~\bibnamefont
  {Zhu}}, \bibinfo {author} {\bibfnamefont {H.}~\bibnamefont {Siegel}},
  \bibinfo {author} {\bibfnamefont {K.}~\bibnamefont {Mitman}}, \emph
  {et~al.},\ }\href {https://doi.org/10.1103/PhysRevD.111.064052} {\bibfield
  {journal} {\bibinfo  {journal} {Phys. Rev. D}\ }\textbf {\bibinfo {volume}
  {111}},\ \bibinfo {pages} {064052} (\bibinfo {year} {2025})},\ \Eprint
  {https://arxiv.org/abs/2312.08588} {arXiv:2312.08588 [gr-qc]} \BibitemShut
  {NoStop}%
\bibitem [{\citenamefont {Islam}\ \emph {et~al.}(2022)\citenamefont {Islam},
  \citenamefont {Field}, \citenamefont {Hughes}, \citenamefont {Khanna},
  \citenamefont {Varma}, \citenamefont {Giesler}, \citenamefont {Scheel},
  \citenamefont {Kidder},\ and\ \citenamefont {Pfeiffer}}]{Islam:2022laz}%
  \BibitemOpen
  \bibfield  {author} {\bibinfo {author} {\bibfnamefont {T.}~\bibnamefont
  {Islam}}, \bibinfo {author} {\bibfnamefont {S.~E.}\ \bibnamefont {Field}},
  \bibinfo {author} {\bibfnamefont {S.~A.}\ \bibnamefont {Hughes}}, \emph
  {et~al.},\ }\href {https://doi.org/10.1103/PhysRevD.106.104025} {\bibfield
  {journal} {\bibinfo  {journal} {Phys. Rev. D}\ }\textbf {\bibinfo {volume}
  {106}},\ \bibinfo {pages} {104025} (\bibinfo {year} {2022})},\ \Eprint
  {https://arxiv.org/abs/2204.01972} {arXiv:2204.01972 [gr-qc]} \BibitemShut
  {NoStop}%
\bibitem [{\citenamefont {K{\"u}chler}\ \emph {et~al.}(2026)\citenamefont
  {K{\"u}chler}, \citenamefont {Comp{\`e}re},\ and\ \citenamefont
  {Pound}}]{Kuchler:2025hwx}%
  \BibitemOpen
  \bibfield  {author} {\bibinfo {author} {\bibfnamefont {L.}~\bibnamefont
  {K{\"u}chler}}, \bibinfo {author} {\bibfnamefont {G.}~\bibnamefont
  {Comp{\`e}re}},\ and\ \bibinfo {author} {\bibfnamefont {A.}~\bibnamefont
  {Pound}},\ }\href {https://doi.org/10.1088/1361-6382/ae2b44} {\bibfield
  {journal} {\bibinfo  {journal} {Class. Quant. Grav.}\ }\textbf {\bibinfo
  {volume} {43}},\ \bibinfo {pages} {015018} (\bibinfo {year} {2026})},\
  \Eprint {https://arxiv.org/abs/2506.02189} {arXiv:2506.02189 [gr-qc]}
  \BibitemShut {NoStop}%
\bibitem [{\citenamefont {Oshita}(2021)}]{Oshita:2021iyn}%
  \BibitemOpen
  \bibfield  {author} {\bibinfo {author} {\bibfnamefont {N.}~\bibnamefont
  {Oshita}},\ }\href {https://doi.org/10.1103/PhysRevD.104.124032} {\bibfield
  {journal} {\bibinfo  {journal} {Phys. Rev. D}\ }\textbf {\bibinfo {volume}
  {104}},\ \bibinfo {pages} {124032} (\bibinfo {year} {2021})},\ \Eprint
  {https://arxiv.org/abs/2109.09757} {arXiv:2109.09757 [gr-qc]} \BibitemShut
  {NoStop}%
\bibitem [{\citenamefont {Ori}\ and\ \citenamefont
  {Thorne}(2000)}]{Ori:2000zn}%
  \BibitemOpen
  \bibfield  {author} {\bibinfo {author} {\bibfnamefont {A.}~\bibnamefont
  {Ori}}\ and\ \bibinfo {author} {\bibfnamefont {K.~S.}\ \bibnamefont
  {Thorne}},\ }\href {https://doi.org/10.1103/PhysRevD.62.124022} {\bibfield
  {journal} {\bibinfo  {journal} {Phys. Rev. D}\ }\textbf {\bibinfo {volume}
  {62}},\ \bibinfo {pages} {124022} (\bibinfo {year} {2000})},\ \Eprint
  {https://arxiv.org/abs/gr-qc/0003032} {arXiv:gr-qc/0003032} \BibitemShut
  {NoStop}%
\bibitem [{\citenamefont {Mino}\ and\ \citenamefont
  {Brink}(2008)}]{Mino:2008at}%
  \BibitemOpen
  \bibfield  {author} {\bibinfo {author} {\bibfnamefont {Y.}~\bibnamefont
  {Mino}}\ and\ \bibinfo {author} {\bibfnamefont {J.}~\bibnamefont {Brink}},\
  }\href {https://doi.org/10.1103/PhysRevD.78.124015} {\bibfield  {journal}
  {\bibinfo  {journal} {Phys. Rev. D}\ }\textbf {\bibinfo {volume} {78}},\
  \bibinfo {pages} {124015} (\bibinfo {year} {2008})},\ \Eprint
  {https://arxiv.org/abs/0809.2814} {arXiv:0809.2814 [gr-qc]} \BibitemShut
  {NoStop}%
\bibitem [{\citenamefont {Hadar}\ and\ \citenamefont
  {Kol}(2011)}]{Hadar:2009ip}%
  \BibitemOpen
  \bibfield  {author} {\bibinfo {author} {\bibfnamefont {S.}~\bibnamefont
  {Hadar}}\ and\ \bibinfo {author} {\bibfnamefont {B.}~\bibnamefont {Kol}},\
  }\href {https://doi.org/10.1103/PhysRevD.84.044019} {\bibfield  {journal}
  {\bibinfo  {journal} {Phys. Rev. D}\ }\textbf {\bibinfo {volume} {84}},\
  \bibinfo {pages} {044019} (\bibinfo {year} {2011})},\ \Eprint
  {https://arxiv.org/abs/0911.3899} {arXiv:0911.3899 [gr-qc]} \BibitemShut
  {NoStop}%
\bibitem [{\citenamefont {Taracchini}\ \emph {et~al.}(2014)\citenamefont
  {Taracchini}, \citenamefont {Buonanno}, \citenamefont {Khanna},\ and\
  \citenamefont {Hughes}}]{Taracchini:2014zpa}%
  \BibitemOpen
  \bibfield  {author} {\bibinfo {author} {\bibfnamefont {A.}~\bibnamefont
  {Taracchini}}, \bibinfo {author} {\bibfnamefont {A.}~\bibnamefont
  {Buonanno}}, \bibinfo {author} {\bibfnamefont {G.}~\bibnamefont {Khanna}},\
  and\ \bibinfo {author} {\bibfnamefont {S.~A.}\ \bibnamefont {Hughes}},\
  }\href {https://doi.org/10.1103/PhysRevD.90.084025} {\bibfield  {journal}
  {\bibinfo  {journal} {Phys. Rev. D}\ }\textbf {\bibinfo {volume} {90}},\
  \bibinfo {pages} {084025} (\bibinfo {year} {2014})},\ \Eprint
  {https://arxiv.org/abs/1404.1819} {arXiv:1404.1819 [gr-qc]} \BibitemShut
  {NoStop}%
\bibitem [{\citenamefont {Watarai}(2024)}]{Watarai:2024huy}%
  \BibitemOpen
  \bibfield  {author} {\bibinfo {author} {\bibfnamefont {D.}~\bibnamefont
  {Watarai}},\ }\href {https://doi.org/10.1103/PhysRevD.110.124029} {\bibfield
  {journal} {\bibinfo  {journal} {Phys. Rev. D}\ }\textbf {\bibinfo {volume}
  {110}},\ \bibinfo {pages} {124029} (\bibinfo {year} {2024})},\ \Eprint
  {https://arxiv.org/abs/2408.16747} {arXiv:2408.16747 [gr-qc]} \BibitemShut
  {NoStop}%
\bibitem [{\citenamefont {Su}\ \emph {et~al.}(2026)\citenamefont {Su},
  \citenamefont {Khera}, \citenamefont {Chowdhuri}, \citenamefont {Casals},\
  and\ \citenamefont {Yang}}]{Su:2026gmp}%
  \BibitemOpen
  \bibfield  {author} {\bibinfo {author} {\bibfnamefont {J.}~\bibnamefont
  {Su}}, \bibinfo {author} {\bibfnamefont {N.}~\bibnamefont {Khera}}, \bibinfo
  {author} {\bibfnamefont {A.}~\bibnamefont {Chowdhuri}}, \emph {et~al.},\
  }\href@noop {} {\bibinfo {title} {{Gravitational Waves from Green's Function
  Decomposition for a Kerr black hole: I. Equatorial ISCO Plunge}}} (\bibinfo
  {year} {2026}),\ \Eprint {https://arxiv.org/abs/2608.17943} {arXiv:2608.17943
  [gr-qc]} \BibitemShut {NoStop}%
\bibitem [{\citenamefont {Weller}\ \emph {et~al.}(2026)\citenamefont {Weller},
  \citenamefont {Laeuger}, \citenamefont {Li}, \citenamefont {Lu},
  \citenamefont {Nathan}, \citenamefont {Ma}, \citenamefont {Chen},\ and\
  \citenamefont {Sun}}]{Weller:2026wjh}%
  \BibitemOpen
  \bibfield  {author} {\bibinfo {author} {\bibfnamefont {C.}~\bibnamefont
  {Weller}}, \bibinfo {author} {\bibfnamefont {A.}~\bibnamefont {Laeuger}},
  \bibinfo {author} {\bibfnamefont {F.}~\bibnamefont {Li}}, \emph {et~al.},\
  }\href@noop {} {\bibinfo {title} {{From driven oscillations to free ringdown:
  a particle plunging into Kerr}}} (\bibinfo {year} {2026}),\ \Eprint
  {https://arxiv.org/abs/2609.09531} {arXiv:2609.09531 [gr-qc]} \BibitemShut
  {NoStop}%
\bibitem [{\citenamefont {Hughes}\ \emph {et~al.}(2019)\citenamefont {Hughes},
  \citenamefont {Apte}, \citenamefont {Khanna},\ and\ \citenamefont
  {Lim}}]{Hughes:2019zmt}%
  \BibitemOpen
  \bibfield  {author} {\bibinfo {author} {\bibfnamefont {S.~A.}\ \bibnamefont
  {Hughes}}, \bibinfo {author} {\bibfnamefont {A.}~\bibnamefont {Apte}},
  \bibinfo {author} {\bibfnamefont {G.}~\bibnamefont {Khanna}},\ and\ \bibinfo
  {author} {\bibfnamefont {H.}~\bibnamefont {Lim}},\ }\href
  {https://doi.org/10.1103/PhysRevLett.123.161101} {\bibfield  {journal}
  {\bibinfo  {journal} {Phys. Rev. Lett.}\ }\textbf {\bibinfo {volume} {123}},\
  \bibinfo {pages} {161101} (\bibinfo {year} {2019})},\ \Eprint
  {https://arxiv.org/abs/1901.05900} {arXiv:1901.05900 [gr-qc]} \BibitemShut
  {NoStop}%
\bibitem [{\citenamefont {Lim}\ \emph {et~al.}(2019)\citenamefont {Lim},
  \citenamefont {Khanna}, \citenamefont {Apte},\ and\ \citenamefont
  {Hughes}}]{Lim:2019xrb}%
  \BibitemOpen
  \bibfield  {author} {\bibinfo {author} {\bibfnamefont {H.}~\bibnamefont
  {Lim}}, \bibinfo {author} {\bibfnamefont {G.}~\bibnamefont {Khanna}},
  \bibinfo {author} {\bibfnamefont {A.}~\bibnamefont {Apte}},\ and\ \bibinfo
  {author} {\bibfnamefont {S.~A.}\ \bibnamefont {Hughes}},\ }\href
  {https://doi.org/10.1103/PhysRevD.100.084032} {\bibfield  {journal} {\bibinfo
   {journal} {Phys. Rev. D}\ }\textbf {\bibinfo {volume} {100}},\ \bibinfo
  {pages} {084032} (\bibinfo {year} {2019})},\ \Eprint
  {https://arxiv.org/abs/1901.05902} {arXiv:1901.05902 [gr-qc]} \BibitemShut
  {NoStop}%
\bibitem [{\citenamefont {Lim}\ \emph {et~al.}(2022)\citenamefont {Lim},
  \citenamefont {Hughes},\ and\ \citenamefont {Khanna}}]{Lim:2022veo}%
  \BibitemOpen
  \bibfield  {author} {\bibinfo {author} {\bibfnamefont {H.}~\bibnamefont
  {Lim}}, \bibinfo {author} {\bibfnamefont {S.~A.}\ \bibnamefont {Hughes}},\
  and\ \bibinfo {author} {\bibfnamefont {G.}~\bibnamefont {Khanna}},\ }\href
  {https://doi.org/10.1103/PhysRevD.105.124030} {\bibfield  {journal} {\bibinfo
   {journal} {Phys. Rev. D}\ }\textbf {\bibinfo {volume} {105}},\ \bibinfo
  {pages} {124030} (\bibinfo {year} {2022})},\ \Eprint
  {https://arxiv.org/abs/2204.06007} {arXiv:2204.06007 [gr-qc]} \BibitemShut
  {NoStop}%
\bibitem [{\citenamefont {Nagni}\ \emph {et~al.}(2026)\citenamefont {Nagni},
  \citenamefont {Nagar}, \citenamefont {Gamba}, \citenamefont {Albanesi},\ and\
  \citenamefont {Bernuzzi}}]{Nagni:2025cdw}%
  \BibitemOpen
  \bibfield  {author} {\bibinfo {author} {\bibfnamefont {L.}~\bibnamefont
  {Nagni}}, \bibinfo {author} {\bibfnamefont {A.}~\bibnamefont {Nagar}},
  \bibinfo {author} {\bibfnamefont {R.}~\bibnamefont {Gamba}}, \emph {et~al.},\
  }\href {https://doi.org/10.1103/11xp-8jtk} {\bibfield  {journal} {\bibinfo
  {journal} {Phys. Rev. D}\ }\textbf {\bibinfo {volume} {113}},\ \bibinfo
  {pages} {044052} (\bibinfo {year} {2026})},\ \Eprint
  {https://arxiv.org/abs/2509.17478} {arXiv:2509.17478 [gr-qc]} \BibitemShut
  {NoStop}%
\bibitem [{\citenamefont {Becker}\ \emph {et~al.}(2026)\citenamefont {Becker},
  \citenamefont {Hughes},\ and\ \citenamefont {Khanna}}]{Becker:2025zzw}%
  \BibitemOpen
  \bibfield  {author} {\bibinfo {author} {\bibfnamefont {D.~R.}\ \bibnamefont
  {Becker}}, \bibinfo {author} {\bibfnamefont {S.~A.}\ \bibnamefont {Hughes}},\
  and\ \bibinfo {author} {\bibfnamefont {G.}~\bibnamefont {Khanna}},\ }\href
  {https://doi.org/10.1103/jyx7-jtt4} {\bibfield  {journal} {\bibinfo
  {journal} {Phys. Rev. D}\ }\textbf {\bibinfo {volume} {113}},\ \bibinfo
  {pages} {084046} (\bibinfo {year} {2026})},\ \Eprint
  {https://arxiv.org/abs/2511.21897} {arXiv:2511.21897 [gr-qc]} \BibitemShut
  {NoStop}%
\bibitem [{\citenamefont {Faggioli}\ \emph {et~al.}(2026)\citenamefont
  {Faggioli}, \citenamefont {Buonanno}, \citenamefont {van~de Meent},\ and\
  \citenamefont {Khanna}}]{Faggioli:2026alx}%
  \BibitemOpen
  \bibfield  {author} {\bibinfo {author} {\bibfnamefont {G.}~\bibnamefont
  {Faggioli}}, \bibinfo {author} {\bibfnamefont {A.}~\bibnamefont {Buonanno}},
  \bibinfo {author} {\bibfnamefont {M.}~\bibnamefont {van~de Meent}},\ and\
  \bibinfo {author} {\bibfnamefont {G.}~\bibnamefont {Khanna}},\ }\href
  {https://doi.org/10.1103/f1lp-z5d2} {\bibfield  {journal} {\bibinfo
  {journal} {Phys. Rev. D}\ }\textbf {\bibinfo {volume} {114}},\ \bibinfo
  {pages} {044091} (\bibinfo {year} {2026})},\ \Eprint
  {https://arxiv.org/abs/2603.19913} {arXiv:2603.19913 [gr-qc]} \BibitemShut
  {NoStop}%
\bibitem [{\citenamefont {Albanesi}\ \emph {et~al.}(2026)\citenamefont
  {Albanesi}, \citenamefont {Bernuzzi},\ and\ \citenamefont
  {Nagar}}]{Albanesi:2026qtx}%
  \BibitemOpen
  \bibfield  {author} {\bibinfo {author} {\bibfnamefont {S.}~\bibnamefont
  {Albanesi}}, \bibinfo {author} {\bibfnamefont {S.}~\bibnamefont {Bernuzzi}},\
  and\ \bibinfo {author} {\bibfnamefont {A.}~\bibnamefont {Nagar}},\ }\href
  {https://doi.org/10.1103/4lgw-26b1} {\bibfield  {journal} {\bibinfo
  {journal} {Phys. Rev. D}\ }\textbf {\bibinfo {volume} {114}},\ \bibinfo
  {pages} {064002} (\bibinfo {year} {2026})},\ \Eprint
  {https://arxiv.org/abs/2603.19413} {arXiv:2603.19413 [gr-qc]} \BibitemShut
  {NoStop}%
\bibitem [{\citenamefont {Sundararajan}\ \emph {et~al.}(2008)\citenamefont
  {Sundararajan}, \citenamefont {Khanna}, \citenamefont {Hughes},\ and\
  \citenamefont {Drasco}}]{Sundararajan:2008zm}%
  \BibitemOpen
  \bibfield  {author} {\bibinfo {author} {\bibfnamefont {P.~A.}\ \bibnamefont
  {Sundararajan}}, \bibinfo {author} {\bibfnamefont {G.}~\bibnamefont
  {Khanna}}, \bibinfo {author} {\bibfnamefont {S.~A.}\ \bibnamefont {Hughes}},\
  and\ \bibinfo {author} {\bibfnamefont {S.}~\bibnamefont {Drasco}},\ }\href
  {https://doi.org/10.1103/PhysRevD.78.024022} {\bibfield  {journal} {\bibinfo
  {journal} {Phys. Rev. D}\ }\textbf {\bibinfo {volume} {78}},\ \bibinfo
  {pages} {024022} (\bibinfo {year} {2008})},\ \Eprint
  {https://arxiv.org/abs/0803.0317} {arXiv:0803.0317 [gr-qc]} \BibitemShut
  {NoStop}%
\bibitem [{\citenamefont {Harms}\ \emph {et~al.}(2014)\citenamefont {Harms},
  \citenamefont {Bernuzzi}, \citenamefont {Nagar},\ and\ \citenamefont
  {Zenginoglu}}]{Harms:2014dqa}%
  \BibitemOpen
  \bibfield  {author} {\bibinfo {author} {\bibfnamefont {E.}~\bibnamefont
  {Harms}}, \bibinfo {author} {\bibfnamefont {S.}~\bibnamefont {Bernuzzi}},
  \bibinfo {author} {\bibfnamefont {A.}~\bibnamefont {Nagar}},\ and\ \bibinfo
  {author} {\bibfnamefont {A.}~\bibnamefont {Zenginoglu}},\ }\href
  {https://doi.org/10.1088/0264-9381/31/24/245004} {\bibfield  {journal}
  {\bibinfo  {journal} {Class. Quant. Grav.}\ }\textbf {\bibinfo {volume}
  {31}},\ \bibinfo {pages} {245004} (\bibinfo {year} {2014})},\ \Eprint
  {https://arxiv.org/abs/1406.5983} {arXiv:1406.5983 [gr-qc]} \BibitemShut
  {NoStop}%
\bibitem [{\citenamefont {Sundararajan}(2008)}]{Sundararajan:2008bw}%
  \BibitemOpen
  \bibfield  {author} {\bibinfo {author} {\bibfnamefont {P.~A.}\ \bibnamefont
  {Sundararajan}},\ }\href {https://doi.org/10.1103/PhysRevD.77.124050}
  {\bibfield  {journal} {\bibinfo  {journal} {Phys. Rev. D}\ }\textbf {\bibinfo
  {volume} {77}},\ \bibinfo {pages} {124050} (\bibinfo {year} {2008})},\
  \Eprint {https://arxiv.org/abs/0803.4482} {arXiv:0803.4482 [gr-qc]}
  \BibitemShut {NoStop}%
\bibitem [{\citenamefont {Yin}\ and\ \citenamefont
  {Lo}(2026)}]{CompanionPaper}%
  \BibitemOpen
  \bibfield  {author} {\bibinfo {author} {\bibfnamefont {Y.}~\bibnamefont
  {Yin}}\ and\ \bibinfo {author} {\bibfnamefont {R.~K.~L.}\ \bibnamefont
  {Lo}},\ }\href@noop {} {\bibinfo {title} {{Waveform Modeling of Generic
  Inspiral-Transition-to-Plunge into Kerr Black Holes}}} (\bibinfo {year}
  {2026}),\ \Eprint {https://arxiv.org/abs/2612.13827} {arXiv:2612.13827
  [gr-qc]} \BibitemShut {NoStop}%
\bibitem [{\citenamefont {Lo}(2024)}]{Lo:2023fvv}%
  \BibitemOpen
  \bibfield  {author} {\bibinfo {author} {\bibfnamefont {R.~K.~L.}\
  \bibnamefont {Lo}},\ }\href {https://doi.org/10.1103/PhysRevD.110.124070}
  {\bibfield  {journal} {\bibinfo  {journal} {Phys. Rev. D}\ }\textbf {\bibinfo
  {volume} {110}},\ \bibinfo {pages} {124070} (\bibinfo {year} {2024})},\
  \Eprint {https://arxiv.org/abs/2306.16469} {arXiv:2306.16469 [gr-qc]}
  \BibitemShut {NoStop}%
\bibitem [{\citenamefont {Yin}\ \emph {et~al.}(2026{\natexlab{a}})\citenamefont
  {Yin}, \citenamefont {Lo},\ and\ \citenamefont {Chen}}]{Yin:2025kls}%
  \BibitemOpen
  \bibfield  {author} {\bibinfo {author} {\bibfnamefont {Y.}~\bibnamefont
  {Yin}}, \bibinfo {author} {\bibfnamefont {R.~K.~L.}\ \bibnamefont {Lo}},\
  and\ \bibinfo {author} {\bibfnamefont {X.}~\bibnamefont {Chen}},\ }\href
  {https://doi.org/10.1103/9ngz-k1lr} {\bibfield  {journal} {\bibinfo
  {journal} {Phys. Rev. D}\ }\textbf {\bibinfo {volume} {113}},\ \bibinfo
  {pages} {124007} (\bibinfo {year} {2026}{\natexlab{a}})},\ \Eprint
  {https://arxiv.org/abs/2511.08673} {arXiv:2511.08673 [gr-qc]} \BibitemShut
  {NoStop}%
\bibitem [{\citenamefont {Lo}\ \emph {et~al.}(2025)\citenamefont {Lo},
  \citenamefont {Sabani},\ and\ \citenamefont {Cardoso}}]{Lo:2025njp}%
  \BibitemOpen
  \bibfield  {author} {\bibinfo {author} {\bibfnamefont {R.~K.~L.}\
  \bibnamefont {Lo}}, \bibinfo {author} {\bibfnamefont {L.}~\bibnamefont
  {Sabani}},\ and\ \bibinfo {author} {\bibfnamefont {V.}~\bibnamefont
  {Cardoso}},\ }\href {https://doi.org/10.1103/PhysRevD.111.124002} {\bibfield
  {journal} {\bibinfo  {journal} {Phys. Rev. D}\ }\textbf {\bibinfo {volume}
  {111}},\ \bibinfo {pages} {124002} (\bibinfo {year} {2025})},\ \Eprint
  {https://arxiv.org/abs/2504.00084} {arXiv:2504.00084 [gr-qc]} \BibitemShut
  {NoStop}%
\bibitem [{\citenamefont {Lo}\ and\ \citenamefont {Yin}(2026)}]{Lo:2025lpo}%
  \BibitemOpen
  \bibfield  {author} {\bibinfo {author} {\bibfnamefont {R.~K.~L.}\
  \bibnamefont {Lo}}\ and\ \bibinfo {author} {\bibfnamefont {Y.}~\bibnamefont
  {Yin}},\ }\href {https://doi.org/10.1103/bljh-l413} {\bibfield  {journal}
  {\bibinfo  {journal} {Phys. Rev. D}\ }\textbf {\bibinfo {volume} {113}},\
  \bibinfo {pages} {L061505} (\bibinfo {year} {2026})},\ \Eprint
  {https://arxiv.org/abs/2512.07937} {arXiv:2512.07937 [gr-qc]} \BibitemShut
  {NoStop}%
\bibitem [{\citenamefont {Yin}(2026)}]{GenericITP}%
  \BibitemOpen
  \bibfield  {author} {\bibinfo {author} {\bibfnamefont {Y.}~\bibnamefont
  {Yin}},\ }\href@noop {} {\bibinfo {title} {{GenericITP.jl}}},\ \bibinfo
  {howpublished} {\url{https://github.com/CuberYyc808/GenericITP.jl}} (\bibinfo
  {year} {2026}),\ \bibinfo {note} {version 0.1.0}\BibitemShut {NoStop}%
\bibitem [{\citenamefont {O'Shaughnessy}\ \emph {et~al.}(2011)\citenamefont
  {O'Shaughnessy}, \citenamefont {Vaishnav}, \citenamefont {Healy},
  \citenamefont {Meeks},\ and\ \citenamefont
  {Shoemaker}}]{OShaughnessy:2011pmr}%
  \BibitemOpen
  \bibfield  {author} {\bibinfo {author} {\bibfnamefont {R.}~\bibnamefont
  {O'Shaughnessy}}, \bibinfo {author} {\bibfnamefont {B.}~\bibnamefont
  {Vaishnav}}, \bibinfo {author} {\bibfnamefont {J.}~\bibnamefont {Healy}},
  \emph {et~al.},\ }\href {https://doi.org/10.1103/PhysRevD.84.124002}
  {\bibfield  {journal} {\bibinfo  {journal} {Phys. Rev. D}\ }\textbf {\bibinfo
  {volume} {84}},\ \bibinfo {pages} {124002} (\bibinfo {year} {2011})},\
  \Eprint {https://arxiv.org/abs/1109.5224} {arXiv:1109.5224 [gr-qc]}
  \BibitemShut {NoStop}%
\bibitem [{Note1()}]{Note1}%
  \BibitemOpen
  \bibinfo {note} {The fiducial plunges have mass ratio $\mu /M=10^{-5}$. The
  eccentric and generic plunges use the plunge parameters $(U_a,\chi
  _a)=(0.2,\pi /3)$ and $(0.2,\pi /2)$ of Ref.~\cite {CompanionPaper},
  respectively, and are computed with \protect \texttt
  {GenericITP.jl}.}\BibitemShut {Stop}%
\bibitem [{\citenamefont {Yin}\ \emph {et~al.}(2026{\natexlab{b}})\citenamefont
  {Yin}, \citenamefont {Lo}, \citenamefont {Watarai},\ and\ \citenamefont
  {Chen}}]{CompanionTail}%
  \BibitemOpen
  \bibfield  {author} {\bibinfo {author} {\bibfnamefont {Y.}~\bibnamefont
  {Yin}}, \bibinfo {author} {\bibfnamefont {R.~K.~L.}\ \bibnamefont {Lo}},
  \bibinfo {author} {\bibfnamefont {D.}~\bibnamefont {Watarai}},\ and\ \bibinfo
  {author} {\bibfnamefont {Y.}~\bibnamefont {Chen}},\ }\href@noop {} {\bibinfo
  {title} {{Orbital Fingerprints in Late-time Tails}}} (\bibinfo {year}
  {2026}{\natexlab{b}}),\ \Eprint {https://arxiv.org/abs/2612.29348}
  {arXiv:2612.29348 [gr-qc]} \BibitemShut {NoStop}%
\bibitem [{Sup()}]{SupplementalMaterial}%
  \BibitemOpen
  \href@noop {} {}\bibinfo {note} {See Supplemental Material at [URL will be
  inserted by publisher] for the derivation of the QNM amplitudes, the test of
  the comparison time, and the derivation of the precession of the radiation
  principal axis.}\BibitemShut {Stop}%
\bibitem [{\citenamefont {Andersson}(1997)}]{Andersson:1996cm}%
  \BibitemOpen
  \bibfield  {author} {\bibinfo {author} {\bibfnamefont {N.}~\bibnamefont
  {Andersson}},\ }\href {https://doi.org/10.1103/PhysRevD.55.468} {\bibfield
  {journal} {\bibinfo  {journal} {Phys. Rev. D}\ }\textbf {\bibinfo {volume}
  {55}},\ \bibinfo {pages} {468} (\bibinfo {year} {1997})},\ \Eprint
  {https://arxiv.org/abs/gr-qc/9607064} {arXiv:gr-qc/9607064} \BibitemShut
  {NoStop}%
\bibitem [{\citenamefont {Detweiler}\ and\ \citenamefont
  {Szedenits}(1979)}]{Detweiler:1979xr}%
  \BibitemOpen
  \bibfield  {author} {\bibinfo {author} {\bibfnamefont {S.~L.}\ \bibnamefont
  {Detweiler}}\ and\ \bibinfo {author} {\bibfnamefont {E.}~\bibnamefont
  {Szedenits}},\ }\href {https://doi.org/10.1086/157182} {\bibfield  {journal}
  {\bibinfo  {journal} {Astrophys. J.}\ }\textbf {\bibinfo {volume} {231}},\
  \bibinfo {pages} {211} (\bibinfo {year} {1979})}\BibitemShut {NoStop}%
\bibitem [{\citenamefont {Maga{\~n}a~Zertuche}\ \emph
  {et~al.}(2025{\natexlab{b}})\citenamefont {Maga{\~n}a~Zertuche},
  \citenamefont {Gao}, \citenamefont {Finch},\ and\ \citenamefont
  {Cook}}]{MaganaZertuche:2025bua}%
  \BibitemOpen
  \bibfield  {author} {\bibinfo {author} {\bibfnamefont {L.}~\bibnamefont
  {Maga{\~n}a~Zertuche}}, \bibinfo {author} {\bibfnamefont {L.}~\bibnamefont
  {Gao}}, \bibinfo {author} {\bibfnamefont {E.}~\bibnamefont {Finch}},\ and\
  \bibinfo {author} {\bibfnamefont {G.~B.}\ \bibnamefont {Cook}},\ }\href
  {https://doi.org/10.1088/1361-6382/ae0233} {\bibfield  {journal} {\bibinfo
  {journal} {Class. Quant. Grav.}\ }\textbf {\bibinfo {volume} {42}},\ \bibinfo
  {pages} {197001} (\bibinfo {year} {2025}{\natexlab{b}})},\ \Eprint
  {https://arxiv.org/abs/2502.03155} {arXiv:2502.03155 [gr-qc]} \BibitemShut
  {NoStop}%
\bibitem [{\citenamefont {Mino}(2003)}]{Mino:2003yg}%
  \BibitemOpen
  \bibfield  {author} {\bibinfo {author} {\bibfnamefont {Y.}~\bibnamefont
  {Mino}},\ }\href {https://doi.org/10.1103/PhysRevD.67.084027} {\bibfield
  {journal} {\bibinfo  {journal} {Phys. Rev. D}\ }\textbf {\bibinfo {volume}
  {67}},\ \bibinfo {pages} {084027} (\bibinfo {year} {2003})},\ \Eprint
  {https://arxiv.org/abs/gr-qc/0302075} {arXiv:gr-qc/0302075} \BibitemShut
  {NoStop}%
\bibitem [{\citenamefont {Kuntz}(2026)}]{Kuntz:2026crc}%
  \BibitemOpen
  \bibfield  {author} {\bibinfo {author} {\bibfnamefont {A.}~\bibnamefont
  {Kuntz}},\ }\href@noop {} {\bibinfo {title} {{The Start Time of Ringdown}}}
  (\bibinfo {year} {2026}),\ \Eprint {https://arxiv.org/abs/2611.05472}
  {arXiv:2611.05472 [gr-qc]} \BibitemShut {NoStop}%
\bibitem [{\citenamefont {De~Amicis}\ \emph
  {et~al.}(2026{\natexlab{b}})\citenamefont {De~Amicis}, \citenamefont
  {Cannizzaro}, \citenamefont {Carullo}, \citenamefont {Kuntz},\ and\
  \citenamefont {Sberna}}]{DeAmicis:2026wqd}%
  \BibitemOpen
  \bibfield  {author} {\bibinfo {author} {\bibfnamefont {M.}~\bibnamefont
  {De~Amicis}}, \bibinfo {author} {\bibfnamefont {E.}~\bibnamefont
  {Cannizzaro}}, \bibinfo {author} {\bibfnamefont {G.}~\bibnamefont {Carullo}},
  \emph {et~al.},\ }\href@noop {} {\bibinfo {title} {{Dynamical quasinormal
  mode excitation II: propagation and convergence in Schwarzschild}}} (\bibinfo
  {year} {2026}{\natexlab{b}}),\ \Eprint {https://arxiv.org/abs/2605.16492}
  {arXiv:2605.16492 [gr-qc]} \BibitemShut {NoStop}%
\bibitem [{\citenamefont {Wang}\ \emph {et~al.}(2025)\citenamefont {Wang},
  \citenamefont {Tang}, \citenamefont {Li},\ and\ \citenamefont
  {Fan}}]{Wang:2025rvn}%
  \BibitemOpen
  \bibfield  {author} {\bibinfo {author} {\bibfnamefont {H.-T.}\ \bibnamefont
  {Wang}}, \bibinfo {author} {\bibfnamefont {S.-P.}\ \bibnamefont {Tang}},
  \bibinfo {author} {\bibfnamefont {P.-C.}\ \bibnamefont {Li}},\ and\ \bibinfo
  {author} {\bibfnamefont {Y.-Z.}\ \bibnamefont {Fan}},\ }\href@noop {}
  {\bibinfo {title} {{Detection of a Higher Harmonic Quasi-normal Mode in the
  Ringdown Signal of GW231123}}} (\bibinfo {year} {2025}),\ \Eprint
  {https://arxiv.org/abs/2509.02047} {arXiv:2509.02047 [gr-qc]} \BibitemShut
  {NoStop}%
\bibitem [{\citenamefont {Siegel}\ \emph {et~al.}(2026)\citenamefont {Siegel},
  \citenamefont {Khusid}, \citenamefont {Isi},\ and\ \citenamefont
  {Farr}}]{Siegel:2025xgb}%
  \BibitemOpen
  \bibfield  {author} {\bibinfo {author} {\bibfnamefont {H.}~\bibnamefont
  {Siegel}}, \bibinfo {author} {\bibfnamefont {N.~M.}\ \bibnamefont {Khusid}},
  \bibinfo {author} {\bibfnamefont {M.}~\bibnamefont {Isi}},\ and\ \bibinfo
  {author} {\bibfnamefont {W.~M.}\ \bibnamefont {Farr}},\ }\href
  {https://doi.org/10.1103/v9xh-8nm3} {\bibfield  {journal} {\bibinfo
  {journal} {Phys. Rev. D}\ }\textbf {\bibinfo {volume} {114}},\ \bibinfo
  {pages} {024050} (\bibinfo {year} {2026})},\ \Eprint
  {https://arxiv.org/abs/2511.02691} {arXiv:2511.02691 [gr-qc]} \BibitemShut
  {NoStop}%
\bibitem [{\citenamefont {Giesler}\ \emph {et~al.}(2019)\citenamefont
  {Giesler}, \citenamefont {Isi}, \citenamefont {Scheel},\ and\ \citenamefont
  {Teukolsky}}]{Giesler:2019uxc}%
  \BibitemOpen
  \bibfield  {author} {\bibinfo {author} {\bibfnamefont {M.}~\bibnamefont
  {Giesler}}, \bibinfo {author} {\bibfnamefont {M.}~\bibnamefont {Isi}},
  \bibinfo {author} {\bibfnamefont {M.~A.}\ \bibnamefont {Scheel}},\ and\
  \bibinfo {author} {\bibfnamefont {S.}~\bibnamefont {Teukolsky}},\ }\href
  {https://doi.org/10.1103/PhysRevX.9.041060} {\bibfield  {journal} {\bibinfo
  {journal} {Phys. Rev. X}\ }\textbf {\bibinfo {volume} {9}},\ \bibinfo {pages}
  {041060} (\bibinfo {year} {2019})},\ \Eprint
  {https://arxiv.org/abs/1903.08284} {arXiv:1903.08284 [gr-qc]} \BibitemShut
  {NoStop}%
\bibitem [{\citenamefont {Dhani}(2021)}]{Dhani:2020nik}%
  \BibitemOpen
  \bibfield  {author} {\bibinfo {author} {\bibfnamefont {A.}~\bibnamefont
  {Dhani}},\ }\href {https://doi.org/10.1103/PhysRevD.103.104048} {\bibfield
  {journal} {\bibinfo  {journal} {Phys. Rev. D}\ }\textbf {\bibinfo {volume}
  {103}},\ \bibinfo {pages} {104048} (\bibinfo {year} {2021})},\ \Eprint
  {https://arxiv.org/abs/2010.08602} {arXiv:2010.08602 [gr-qc]} \BibitemShut
  {NoStop}%
\bibitem [{\citenamefont {Pani}\ \emph {et~al.}(2012)\citenamefont {Pani},
  \citenamefont {Cardoso}, \citenamefont {Gualtieri}, \citenamefont {Berti},\
  and\ \citenamefont {Ishibashi}}]{Pani:2012bp}%
  \BibitemOpen
  \bibfield  {author} {\bibinfo {author} {\bibfnamefont {P.}~\bibnamefont
  {Pani}}, \bibinfo {author} {\bibfnamefont {V.}~\bibnamefont {Cardoso}},
  \bibinfo {author} {\bibfnamefont {L.}~\bibnamefont {Gualtieri}}, \emph
  {et~al.},\ }\href {https://doi.org/10.1103/PhysRevD.86.104017} {\bibfield
  {journal} {\bibinfo  {journal} {Phys. Rev. D}\ }\textbf {\bibinfo {volume}
  {86}},\ \bibinfo {pages} {104017} (\bibinfo {year} {2012})},\ \Eprint
  {https://arxiv.org/abs/1209.0773} {arXiv:1209.0773 [gr-qc]} \BibitemShut
  {NoStop}%
\bibitem [{\citenamefont {Estell{\'e}s}\ \emph {et~al.}(2022)\citenamefont
  {Estell{\'e}s}, \citenamefont {Colleoni}, \citenamefont
  {Garc{\'\i}a-Quir{\'o}s}, \citenamefont {Husa}, \citenamefont {Keitel},
  \citenamefont {Mateu-Lucena}, \citenamefont {Planas},\ and\ \citenamefont
  {Ramos-Buades}}]{Estelles:2021gvs}%
  \BibitemOpen
  \bibfield  {author} {\bibinfo {author} {\bibfnamefont {H.}~\bibnamefont
  {Estell{\'e}s}}, \bibinfo {author} {\bibfnamefont {M.}~\bibnamefont
  {Colleoni}}, \bibinfo {author} {\bibfnamefont {C.}~\bibnamefont
  {Garc{\'\i}a-Quir{\'o}s}}, \emph {et~al.},\ }\href
  {https://doi.org/10.1103/PhysRevD.105.084040} {\bibfield  {journal} {\bibinfo
   {journal} {Phys. Rev. D}\ }\textbf {\bibinfo {volume} {105}},\ \bibinfo
  {pages} {084040} (\bibinfo {year} {2022})},\ \Eprint
  {https://arxiv.org/abs/2105.05872} {arXiv:2105.05872 [gr-qc]} \BibitemShut
  {NoStop}%
\bibitem [{\citenamefont {Yang}\ \emph {et~al.}(2012)\citenamefont {Yang},
  \citenamefont {Nichols}, \citenamefont {Zhang}, \citenamefont {Zimmerman},
  \citenamefont {Zhang},\ and\ \citenamefont {Chen}}]{Yang:2012he}%
  \BibitemOpen
  \bibfield  {author} {\bibinfo {author} {\bibfnamefont {H.}~\bibnamefont
  {Yang}}, \bibinfo {author} {\bibfnamefont {D.~A.}\ \bibnamefont {Nichols}},
  \bibinfo {author} {\bibfnamefont {F.}~\bibnamefont {Zhang}}, \emph {et~al.},\
  }\href {https://doi.org/10.1103/PhysRevD.86.104006} {\bibfield  {journal}
  {\bibinfo  {journal} {Phys. Rev. D}\ }\textbf {\bibinfo {volume} {86}},\
  \bibinfo {pages} {104006} (\bibinfo {year} {2012})},\ \Eprint
  {https://arxiv.org/abs/1207.4253} {arXiv:1207.4253 [gr-qc]} \BibitemShut
  {NoStop}%
\bibitem [{\citenamefont {Berti}\ and\ \citenamefont
  {Klein}(2014)}]{Berti:2014fga}%
  \BibitemOpen
  \bibfield  {author} {\bibinfo {author} {\bibfnamefont {E.}~\bibnamefont
  {Berti}}\ and\ \bibinfo {author} {\bibfnamefont {A.}~\bibnamefont {Klein}},\
  }\href {https://doi.org/10.1103/PhysRevD.90.064012} {\bibfield  {journal}
  {\bibinfo  {journal} {Phys. Rev. D}\ }\textbf {\bibinfo {volume} {90}},\
  \bibinfo {pages} {064012} (\bibinfo {year} {2014})},\ \Eprint
  {https://arxiv.org/abs/1408.1860} {arXiv:1408.1860 [gr-qc]} \BibitemShut
  {NoStop}%
\bibitem [{Note2()}]{Note2}%
  \BibitemOpen
  \bibinfo {note} {The \protect \texttt {qnm} function is available in \protect
  \texttt {GeneralizedSasakiNakamura.jl}{} from version 0.10.0 onward, at
  \protect \url
  {https://github.com/ricokaloklo/GeneralizedSasakiNakamura.jl}.}\BibitemShut
  {Stop}%
\end{thebibliography}%

\clearpage
\glsresetall
\onecolumngrid
\begin{center}
{\large\bfseries Supplemental Material for ``Ringdown Universality of Generic Plunges''\par}
\vspace{10pt}
{\normalsize Yucheng Yin\,\orcidlink{0009-0000-1715-731X}$^{1,2}$, Rico K. L. Lo\,\orcidlink{0000-0003-1561-6716}$^{3}$, Daiki Watarai\,\orcidlink{0009-0002-7569-5823}$^{2,4}$, and Yanbei Chen\,\orcidlink{0000-0002-9730-9463}$^{2}$\par}
\vspace{6pt}
{\small\itshape
$^{1}$Leinweber Forum for Theoretical Physics, California Institute of Technology, Pasadena, CA 91125, USA\\
$^{2}$TAPIR, Walter Burke Institute for Theoretical Physics, California Institute of Technology, Pasadena, CA 91125, USA\\
$^{3}$Institute for Cosmic Ray Research, The University of Tokyo, Chiba 277-8582, Japan\\
$^{4}$Research Center for the Early Universe (RESCEU), Graduate School of Science, The University of Tokyo, Tokyo 113-0033, Japan\par}
\end{center}
\vspace{12pt}
\twocolumngrid

\setcounter{equation}{0}
\setcounter{figure}{0}
\setcounter{table}{0}
\setcounter{section}{0}
\renewcommand{\theequation}{S\arabic{equation}}
\renewcommand{\thefigure}{S\arabic{figure}}
\renewcommand{\thetable}{S\arabic{table}}
\renewcommand{\thesection}{S.\arabic{section}}
\renewcommand{\theHfigure}{S\arabic{figure}}
\renewcommand{\theHequation}{S\arabic{equation}}
\renewcommand{\theHsection}{S.\arabic{section}}
\setcounter{secnumdepth}{1}

\glsaddall

Equation, figure, and table numbers without the prefix S refer to those in the Letter. We work in the \gls{BL} coordinates $(t,r,\theta,\varphi)$ around a Kerr \gls{BH} of mass $M$ and spin $a$. The horizons $r_\pm\equiv M\pm\sqrt{M^2-a^2}$ are the roots of $\Delta\equiv r^2-2Mr+a^2$. The outer horizon rotates with the angular velocity $\Omega_{\rm H}\equiv a/(r_+^2+a^2)$ and has the surface gravity $\kappa\equiv(r_+-r_-)/[2(r_+^2+a^2)]$. We use the tortoise coordinate $\rs$, defined by $\diff\rs/\diff r=(r^2+a^2)/\Delta$, and the retarded time $u\equiv t-\rs$. A particle of mass $\mu$ finally plunges along a geodesic with rescaled energy $\mathcal{E}$, axial angular momentum $\mathcal{L}_z$, and Carter constant $\mathcal{Q}$.

\section{QNM amplitudes from the Green's function}

The waveform $h_+-ih_\times=\sum_{\ell m}h_{\ell m}$ at a large distance $r$ in the direction $(\theta,\varphi)$ is computed using the \gls{SN}-\gls{IBP} method introduced in the companion paper~\cite{CompanionPaper,Yin:2025kls}, which gives
\begin{equation}\label{eq:sm_waveform}
    h_{\ell m}(u)=-\frac{2\mu}{r}\int_{-\infty}^{\infty}\diff\omega\,\frac{Z_{\ell m}(\omega)}{\omega^2}\,{}_{-2}S_{\ell m}^{a\omega}(\theta)\,\e^{-i\omega u+im\varphi},
\end{equation}
with
\begin{equation}\label{eq:sm_Z}
\begin{aligned}
    Z_{\ell m}(\omega)&=\frac{\mathcal{I}_{\ell m}(\omega)}{2i\omega B^{\rm inc}_{\rm T}(\omega)},\\
    \mathcal{I}_{\ell m}(\omega)&=\int_{\lambda_0}^{\lambda_{\rm H}}\mathcal{K}_{\ell m\omega}(\lambda)\,\e^{i[\omega v(\lambda)-m\tilde\varphi(\lambda)]}\diff\lambda .
\end{aligned}
\end{equation}
Here ${}_{-2}S_{\ell m}^{a\omega}$ is the \gls{SWSH}, and $\lambda$ is the Mino time~\cite{Mino:2003yg}, with $\diff\tau=(r^2+a^2\cos^2\theta)\,\diff\lambda$, running from the start time $\lambda_0$ to the horizon crossing time $\lambda_{\rm H}$. The ingoing Kerr coordinates are $v=t+\rs$ and $\tilde\varphi=\varphi+\int a\,\diff r/\Delta$, and $\mathcal{K}_{\ell m\omega}$ is the source kernel defined in the companion paper, divided by $\mu$. The radial Teukolsky equation is solved with the ``in'' solution $R^{\rm in}_{\ell m\omega}$, which is purely ingoing at the horizon,
\begin{equation}\label{eq:sm_Rin}
    R^{\rm in}_{\ell m\omega}\simeq
    \begin{cases}
        B^{\rm trans}_{\rm T}\,\Delta^2 \e^{-ik_{\rm H}\rs}, & r\to r_+,\\
        B^{\rm inc}_{\rm T}\,r^{-1} \e^{-i\omega\rs}+B^{\rm ref}_{\rm T}\,r^3 \e^{i\omega\rs}, & r\to\infty,
    \end{cases}
\end{equation}
where $k_{\rm H}\equiv\omega-m\Omega_{\rm H}$, and $B^{\rm trans}_{\rm T}$, $B^{\rm inc}_{\rm T}$, and $B^{\rm ref}_{\rm T}$ are the transmission, incidence, and reflection amplitudes, respectively.

\begin{figure}[htpb!]
    \centering
    \includegraphics[width=\columnwidth]{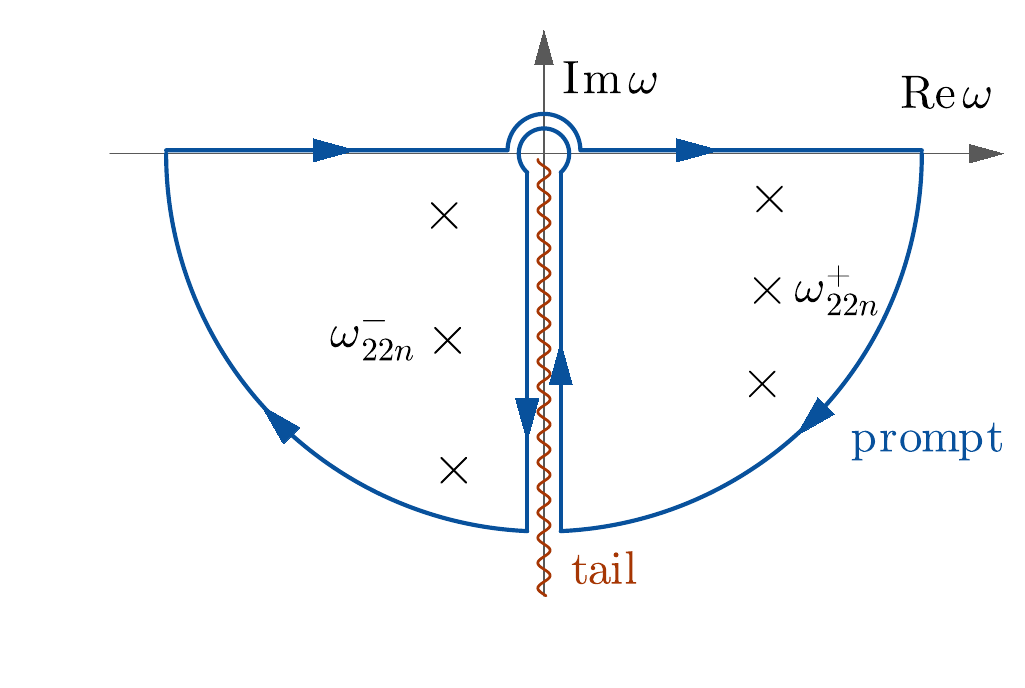}
    \caption{Integration contour in the complex $\omega$ plane. Crosses mark the regular and mirror \acrshort{QNM} poles $\omega^\pm_{22n}$ ($n=0,1,2$) at $a=0.9M$. The wavy line is the branch cut on the negative imaginary axis.}
    \label{fig:sm_contour}
\end{figure}
For $u>u_{\rm LR}$, with $u_{\rm LR}$ the retarded time at which the particle crosses the \gls{LR}, we close the contour in the lower half plane~\cite{Leaver:1986gd,Andersson:1996cm}, as shown in Fig.~\ref{fig:sm_contour}. The waveform defined in Eq.~\eqref{eq:sm_waveform} can then be decomposed into
\begin{equation}\label{eq:sm_decomposition}
    h_{\ell m}=h^{\rm prompt}_{\ell m}+h^{\rm QNM}_{\ell m}+h^{\rm tail}_{\ell m},
\end{equation}
where the three terms come from the large arc, the zeros $\omega_q$ of $B^{\rm inc}_{\rm T}$, and the branch cut, respectively~\cite{CompanionTail}. Near each zero, labeled by $q=(\ell,m,n,\pm)$ as in the main text,
\begin{equation}\label{eq:sm_alpha}
    B^{\rm inc}_{\rm T}(\omega)=\alpha_q(\omega-\omega_q)+O\big((\omega-\omega_q)^2\big),
\end{equation}
and the clockwise contour gives
\begin{equation}\label{eq:sm_residue}
\begin{aligned}
    h^{\rm QNM}_{\ell m}&=-\frac{2\mu}{r}\sum_{n,\pm}(-2\pi i)\frac{\mathcal{I}_{\ell m}(\omega_q)}{2i\omega_q^3\alpha_q}\,{}_{-2}S_{\ell m}^{a\omega_q}(\theta)\\
    &\quad\times \e^{-i\omega_q u+im\varphi}\\
    &=\frac{\mu}{r}\sum_{n,\pm}\mathcal{C}_q\,{}_{-2}S_{\ell m}^{a\omega_q}(\theta)\,\e^{-i\omega_q u+im\varphi},
\end{aligned}
\end{equation}
with $\mathcal{C}_q$ given by Eq.~\eqref{eq:qnm_pole_amplitude}. Summing over $(\ell,m)$ gives Eq.~\eqref{eq:qnm_fit}. Under ${(m,\omega)\to(-m,-\bar\omega)}$, with the overbar denoting complex conjugation, the radial Teukolsky equation turns into its complex conjugate. The zeros of $B^{\rm inc}_{\rm T}$ therefore come in pairs,
\begin{equation}\label{eq:sm_mirror}
    \omega^-_{\ell mn}=-\bar\omega^+_{\ell,-m,n}.
\end{equation}
For equatorial orbits, $Z_{\ell,-m}(-\bar\omega)=(-1)^\ell\,\overline{Z_{\ell m}(\omega)}$, so that $\mathcal{C}^-_{\ell,-m,n}=(-1)^\ell\,\bar{\mathcal{C}}^+_{\ell mn}$. Inclination breaks this relation.

In Eq.~\eqref{eq:sm_residue}, $\mathcal{I}_{\ell m}(\omega_q)$ is the analytic continuation of $\mathcal{I}_{\ell m}(\omega)$ from the real axis. Near the horizon, by defining $s\equiv\lambda_{\rm H}-\lambda$, we write
\begin{equation}\label{eq:sm_horizon_orbit}
\begin{aligned}
    r-r_+&\simeq P_+s,\\
    t&\simeq-\rs\simeq-\frac{\ln(r-r_+)}{2\kappa},\\
    \varphi&\simeq\Omega_{\rm H}t,
\end{aligned}
\end{equation}
where $P_+\equiv\mathcal{E}(r_+^2+a^2)-a\mathcal{L}_z$ is $|\diff r/\diff\lambda|$ evaluated at the horizon. With $R_{\ell m\omega}^{\rm in}\propto\Delta^2 \e^{-ik_{\rm H}\rs}$ from Eq.~\eqref{eq:sm_Rin}, we have
\begin{equation}\label{eq:sm_horizon_phase}
    R_{\ell m\omega}^{\rm in} \e^{i(\omega t-m\varphi)}\propto\Delta^2 \e^{-2ik_{\rm H}\rs}\propto s^{2-ik_{\rm H}/\kappa}.
\end{equation}
The near-horizon expansion of the integrand in Eq.~\eqref{eq:sm_Z} can be expressed as
\begin{equation}\label{eq:sm_horizon}
    \begin{aligned}
        \mathcal{K}_{\ell m\omega}\e^{i(\omega v-m\tilde\varphi)}&=s^{\nu-1}G(s),\\
        G(s)&=\sum_{j\geq0}g_js^j,
    \end{aligned}
\end{equation}
with $\nu=1-ik_{\rm H}/\kappa$. The factor $s^{\nu-1}=s^{-ik_{\rm H}/\kappa}$ comes from $\e^{-2ik_{\rm H}\rs}$ in Eq.~\eqref{eq:sm_horizon_phase}, while the factor $s^2$ from $\Delta^2$ is removed by the second radial derivative in the kernel. The integral converges at $s=0$ only for ${\rm Re}\,\nu>0$, that is ${\rm Im}\,\omega>-\kappa$. At $a=0.9M$, $\kappa\simeq0.152/M$. The $(2,2,0,\pm)$ modes, with ${\rm Im}\,\omega_{220}^+\simeq-0.065/M$ and ${\rm Im}\,\omega_{220}^-\simeq-0.088/M$, lie inside this region. The overtones with $n\geq1$ (e.g., ${\rm Im}\,\omega_{221}^+\simeq-0.195/M$) lie outside.

\begin{figure*}[htpb!]
    \centering
    \includegraphics[width=\textwidth]{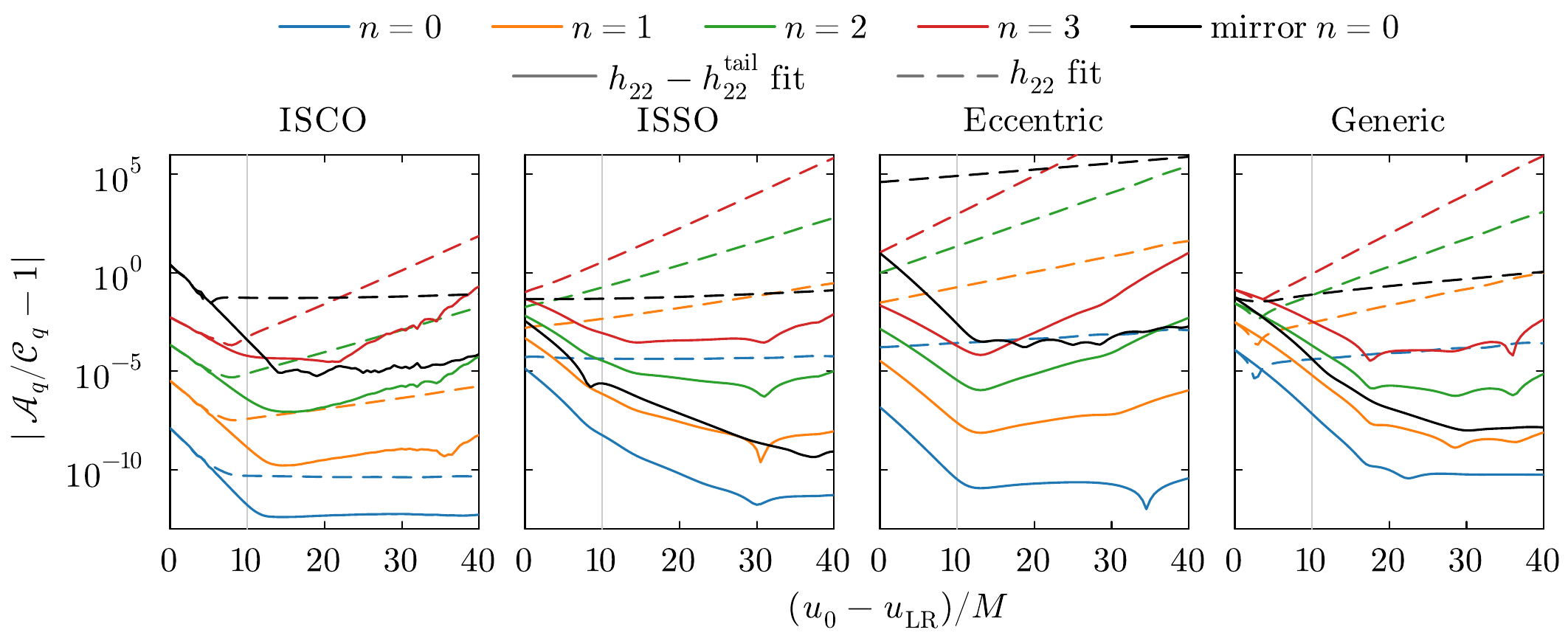}
    \caption{Relative difference between the fitted amplitudes $\mathcal{A}_q$ and the exact amplitudes $\mathcal{C}_q$ of the $(2,2,n,+)$ modes with $n=0$--$3$ and the $(2,2,0,-)$ mode, as a function of the fit starting time $u_0$, for the four fiducial plunges. Solid lines fit $h_{22}-h_{22}^{\rm tail}$ and dashed lines fit $h_{22}$. The vertical line marks $u_0=u_{\rm LR}+10M$.}
    \label{fig:sm_fit}
\end{figure*}

Following Refs.~\cite{Detweiler:1979xr,Zhang:2013ksa,DellaRocca:2025zbe}, we regularize the integral by subtracting the divergent terms below a small $s_c$ and adding back their integrals,
\begin{equation}\label{eq:sm_fp}
\begin{aligned}
    \mathcal{I}^{\rm FP}_{\ell m}={}&\int_{s_c}^{s_0}s^{\nu-1}G(s)\,\diff s\\
    &+\int_0^{s_c}s^{\nu-1}\Big[G(s)-\sum_{j=0}^{N}g_js^j\Big]\diff s\\
    &+\sum_{j=0}^{N}\frac{g_j\,s_c^{\nu+j}}{\nu+j},
\end{aligned}
\end{equation}
where $s_0=\lambda_{\rm H}-\lambda_0$ and ${N>-{\rm Re}\,\nu-1}$. The bracket is $O(s^{N+1})$, so this condition makes the second integral convergent. The last sum uses $\int_0^{s_c}s^{\nu+j-1}\diff s=s_c^{\nu+j}/(\nu+j)$, which holds for ${\rm Re}\,\nu>-j$ and is continued analytically to other $\nu$. The resulting poles at $\nu=-j$ cancel in the full response $Z_{\ell m}$ and do not appear in the waveform. For ${\rm Re}\,\nu>0$, $\mathcal{I}^{\rm FP}_{\ell m}=\mathcal{I}_{\ell m}$. Equation~\eqref{eq:sm_fp} is independent of $s_c$ and $N$, and gives the analytic continuation used in Eq.~\eqref{eq:qnm_pole_amplitude}. We take $s_c$ at the edge of the near-horizon panels of the companion paper~\cite{CompanionPaper} and expand $G$ in shifted Chebyshev polynomials, which keeps all powers of $s$ in the truncated polynomial. Numerically, we have
\begin{equation}\label{eq:sm_chebyshev}
\begin{aligned}
    G(s)&=\sum_kc_kT_k\!\left(\frac{2s}{s_c}-1\right),\\
    T_k(2\xi-1)&=\sum_jp_{kj}\xi^j,\\
    \int_0^{s_c}s^{\nu-1}G(s)\,\diff s&\to s_c^{\nu}\sum_kc_k\sum_j\frac{p_{kj}}{\nu+j}.
\end{aligned}
\end{equation}
The coefficients $p_{kj}$ alternate in sign and grow quickly, so the last sum requires extended precision. We compute the \gls{QNM} frequencies using the \texttt{qnm} function in \GSNCode{}~\cite{Lo:2023fvv,Lo:2025njp},\footnote{The \texttt{qnm} function is available in \GSNCode{} from version 0.10.0 onward, at \url{https://github.com/ricokaloklo/GeneralizedSasakiNakamura.jl}.} as well as $\alpha_q$ and the radial functions at complex $\omega$ with the same code.

\section{Choice of the comparison time}

In the main text, we compare the \gls{QNM} waveforms reconstructed from first principles at $u=u_{\rm LR}+10M$. This reconstruction holds only once the waveform is dominated by \glspl{QNM}, so it cannot be extended to arbitrarily early times. To check if the \gls{QNM} prescription is already stable at $u_{\rm LR}+10M$, we fit the $(2,2)$ waveforms of Fig.~\ref{fig:PlungeWaveforms} with \glspl{QNM} and examine whether the fitted amplitudes have become stable by this time. We include the $16$ modes $(2,2,0-7,\pm)$ in the fit and use the same approach as in the \texttt{qnmfits} code~\cite{MaganaZertuche:2025bua} except that we fit the complex waveform in the direction of Fig.~\ref{fig:PlungeWaveforms} and include the \gls{SWSH} of each mode in the fit basis. The result is given by
\begin{equation}\label{eq:sm_fit}
    h_{22}^{\rm fit}=\frac{\mu}{r}\sum_{n=0}^{7}\sum_{\pm}\mathcal{A}_{22n}^\pm\,{}_{-2}S_{22}^{a\omega_{22n}^\pm}(\theta)\,\e^{-i\omega_{22n}^\pm u+2i\varphi},
\end{equation}
on $u_0\leq u\leq u_{\rm LR}+100M$.  The fitted amplitudes $\mathcal{A}_q$ change with the fit starting time $u_0$. We examine whether they approach the amplitudes $\mathcal{C}_q$ in Eq.~\eqref{eq:qnm_pole_amplitude} and become stable over a range of $u_0$ by defining the relative deviation by
\begin{equation}\label{eq:sm_fit_error}
    \epsilon_q(u_0)=\left|\frac{\mathcal{A}_q(u_0)}{\mathcal{C}_q}-1\right|.
\end{equation}
We fit both $h_{22}$ and $h_{22}-h_{22}^{\rm tail}$, where $h_{22}^{\rm tail}$ is the late-time tail that comes from the branch cut illustrated in Fig.~\ref{fig:sm_contour}. The computation and properties of the tails are discussed in detail in Ref.~\cite{CompanionTail}.

Figure~\ref{fig:sm_fit} shows $\epsilon_q$ as a function of $u_0$. With the tail subtracted, $\epsilon_q$ drops quickly. At $u_{\rm LR}+10M$, for the regular modes, it is below $10^{-7}$ for $n=0$ and below $10^{-5}$ for $n=1$ in all four fiducial plunges. It then reaches a plateau at $10^{-12}$--$10^{-10}$ for $n=0$ and $10^{-10}$--$10^{-8}$ for $n=1$ by about $u_{\rm LR}+17M$. The fitted amplitudes are nearly independent of $u_0$ afterwards. The ringdown is therefore already well described by \glspl{QNM} at $u_{\rm LR}+10M$, which justifies the comparison time of the main text and the results in Fig.~\ref{fig:QNMHeatmap}.

Without the subtraction, the fits are much less stable. For the eccentric, \gls{ISSO}, and generic plunges, $\epsilon_q$ stays above $10^{-5}$ for $n=0$ and reaches $10^{-2}$ or larger for $n\geq2$. Tails in these cases are strong enough to contaminate the early ringdown~\cite{CompanionTail}, which mostly degrades the fits of the higher overtones. Accounting for the tail is thus necessary for a precise \gls{QNM} fit, especially for eccentric and generic plunges.

\section{Precession of the radiation axis}
In Eq.~\eqref{eq:radiation_axis}, the components of $\bm{h}$ are the five $\ell=2$ mode amplitudes obtained by projecting the waveform onto the spin-weighted spherical harmonics ${}_{-2}Y_{2m}(\theta,\varphi)$ and dividing by $\mu/r$. Each spheroidal mode ${}_{-2}S_{\ell'm}^{a\omega}$ with $\ell'=2,3,4,\dots$ enters $h_{2m}$ through its spherical-spheroidal mixing coefficient $\langle{}_{-2}Y_{2m}|{}_{-2}S_{\ell'm}^{a\omega}\rangle$~\cite{Berti:2014fga}. For the $\ell'=2$ \glspl{QNM}, this coefficient differs from unity by about $1\%$, and for the $\ell'=3$ \glspl{QNM} it is about $0.1$. Approximating the former by unity and neglecting the latter, Eq.~\eqref{eq:sm_residue} gives the \gls{QNM} parts $h_{2m}\simeq\sum_{n,\pm}\mathcal{C}_q\,\e^{-i\omega_qu}$. The five-dimensional angular momentum operators act on the index $m$. Their $x$, $y$, and $z$ components and the raising operator $\hat{L}_+\equiv\hat{L}_x+i\hat{L}_y$ are given by
\begin{equation}\label{eq:sm_L}
\begin{aligned}
    \hat{L}_x&=\frac{1}{2}\begin{pmatrix}0&2&0&0&0\\2&0&\sqrt{6}&0&0\\0&\sqrt{6}&0&\sqrt{6}&0\\0&0&\sqrt{6}&0&2\\0&0&0&2&0\end{pmatrix},\\
    \hat{L}_y&=\frac{i}{2}\begin{pmatrix}0&-2&0&0&0\\2&0&-\sqrt{6}&0&0\\0&\sqrt{6}&0&-\sqrt{6}&0\\0&0&\sqrt{6}&0&-2\\0&0&0&2&0\end{pmatrix},\\
    \hat{L}_z&={\rm diag}(2,1,0,-1,-2),\\
    \hat{L}_+\bm{h}&=(2h_{21},\sqrt{6}h_{20},\sqrt{6}h_{2,-1},2h_{2,-2},0)^T.
\end{aligned}
\end{equation}

At each $u$, the tensor $T_{ab}\equiv\langle\hat{L}_{(a}\hat{L}_{b)}\rangle$ in Eq.~\eqref{eq:radiation_axis} is a real symmetric $3\times3$ matrix, whose entries are quadratic in $\bm{h}(u)$. Since $\hat{L}^2=\hat{L}_x^2+\hat{L}_y^2+\hat{L}_z^2=6$, its trace is $T_{xx}+T_{yy}+T_{zz}=6$. Its five independent entries are therefore given by the real $T_{zz}$ and two complex components,
\begin{equation}\label{eq:sm_tensor}
\begin{aligned}
    T_{zz}&=\langle\hat{L}_z^2\rangle,\\
    \mathcal{T}_1&\equiv T_{xz}+iT_{yz}=\tfrac{1}{2}\langle\hat{L}_+\hat{L}_z+\hat{L}_z\hat{L}_+\rangle,\\
    \mathcal{T}_2&\equiv\tfrac{1}{2}(T_{xx}-T_{yy})+iT_{xy}=\tfrac{1}{2}\langle\hat{L}_+^2\rangle.
\end{aligned}
\end{equation}
The component $\mathcal{T}_1$ mixes the $z$ axis with the equatorial plane and tilts the principal axis, while $\mathcal{T}_2$ describes the anisotropy within the equatorial plane. Using Eq.~\eqref{eq:sm_L}, we obtain
\begin{equation}\label{eq:sm_bilinear}
\begin{aligned}
    \bm{h}^\dagger\bm{h}\,T_{zz}&=4\left(|h_{22}|^2+|h_{2,-2}|^2\right)+|h_{21}|^2+|h_{2,-1}|^2,\\
    \bm{h}^\dagger\bm{h}\,\mathcal{T}_1&=3\left(\bar{h}_{22}h_{21}-\bar{h}_{2-1}h_{2,-2}\right)\\
    &\quad+\frac{\sqrt{6}}{2}\left(\bar{h}_{21}h_{20}-\bar{h}_{20}h_{2,-1}\right),\\
    \bm{h}^\dagger\bm{h}\,\mathcal{T}_2&=\sqrt{6}\left(\bar{h}_{22}h_{20}+\bar{h}_{20}h_{2,-2}\right)+3\bar{h}_{21}h_{2,-1}.
\end{aligned}
\end{equation}

The principal axis of the radiation $\bm{v}$ is the unit eigenvector of $T$ with the largest eigenvalue $\Lambda$, $T\bm{v}=\Lambda\bm{v}$, with the sign chosen so that $v_z>0$. As in the main text, we project it onto the equatorial plane as $\zeta\equiv v_x+iv_y=\sin v_\theta\,\e^{iv_\varphi}$. Adding $i$ times the $y$ component of $T\bm{v}=\Lambda\bm{v}$ to its $x$ component gives
\begin{equation}\label{eq:sm_eigen}
\begin{aligned}
    \Lambda\zeta&=T_{xx}v_x+T_{xy}v_y+\mathcal{T}_1v_z\\
    &\quad+i\left(T_{xy}v_x+T_{yy}v_y\right)\\
    &=\frac{6-T_{zz}}{2}\,\zeta+\mathcal{T}_2\bar\zeta+\mathcal{T}_1v_z,
\end{aligned}
\end{equation}
where we have used $v_x=(\zeta+\bar\zeta)/2$, $v_y=(\zeta-\bar\zeta)/(2i)$, and $T_{xx}+T_{yy}=6-T_{zz}$. The $z$ component of $T\bm{v}=\Lambda\bm{v}$ can be simplified to
\begin{equation}\label{eq:sm_eigen_z}
    (\Lambda-T_{zz})\,v_z={\rm Re}\,(\bar{\mathcal{T}}_1\zeta).
\end{equation}

In the extreme case where only $h_{2\pm2}$ are present, Eq.~\eqref{eq:sm_bilinear} gives $T_{zz}=4$ and $\mathcal{T}_1=\mathcal{T}_2=0$, so $T={\rm diag}(1,1,4)$. Its largest eigenvalue is $\Lambda=T_{zz}=4$, and the principal axis $\bm{v}$ is exactly the $z$ axis. When $h_{2\pm1}$ and $h_{20}$ are small but nonzero, $\mathcal{T}_1$ and $\mathcal{T}_2$ become small. As a result, $\Lambda$ departs slightly from $T_{zz}$, and $\bm{v}$ tilts slightly away from the $z$ axis. To solve for this tilt, we move the first term on the right of Eq.~\eqref{eq:sm_eigen} to the left, so that the coefficient of $\zeta$ becomes
\begin{equation}\label{eq:sm_gap}
    \Lambda-\frac{6-T_{zz}}{2}=\mathcal{T}_0+(\Lambda-T_{zz}),\quad\mathcal{T}_0\equiv\frac{3T_{zz}-6}{2}.
\end{equation}
The quantity $\mathcal{T}_0$ has a simple meaning. At $\mathcal{T}_1=\mathcal{T}_2=0$, the tensor is $T={\rm diag}\big((6-T_{zz})/2,(6-T_{zz})/2,T_{zz}\big)$, and $\mathcal{T}_0$ is the gap between its largest eigenvalue $T_{zz}$ and the other two. In the extreme case above, $\mathcal{T}_0=4-1=3$. A larger gap makes the principal axis harder to tilt. With Eq.~\eqref{eq:sm_gap}, Eq.~\eqref{eq:sm_eigen} becomes
\begin{equation}\label{eq:sm_eigen_gap}
    \mathcal{T}_0\,\zeta=\mathcal{T}_1+\mathcal{T}_2\bar\zeta-(\Lambda-T_{zz})\,\zeta+\mathcal{T}_1(v_z-1).
\end{equation}

We now treat $\mathcal{T}_1$ and $\mathcal{T}_2$ as first-order small quantities and solve Eq.~\eqref{eq:sm_eigen_gap} order by order. If only the first term on the right is kept, $\zeta=\mathcal{T}_1/\mathcal{T}_0$, so $\zeta$ is also of first order in $\mathcal{T}_{1,2}$. Equation~\eqref{eq:sm_eigen_z} then shows that $\Lambda-T_{zz}$ is of second order, because its right hand side is a product of $\mathcal{T}_1$ and $\zeta$. The normalization of $\bm{v}$ gives $v_z=(1-|\zeta|^2)^{1/2}=1-|\zeta|^2/2+\dots$, so $v_z-1$ is of second order as well. The last two terms of Eq.~\eqref{eq:sm_eigen_gap} are therefore of third order, and we drop them. The second term $\mathcal{T}_2\bar\zeta$ is of second order. Inserting the first-order solution $\bar\zeta=\bar{\mathcal{T}}_1/\mathcal{T}_0$ into it, where $\mathcal{T}_0$ is real, gives the solution to second order,
\begin{equation}\label{eq:sm_zeta_tensor}
    \zeta=\frac{\mathcal{T}_1}{\mathcal{T}_0}+\frac{\mathcal{T}_2\bar{\mathcal{T}}_1}{\mathcal{T}_0^2}+O(|\mathcal{T}_{1,2}|^3).
\end{equation}

We now evaluate $\mathcal{T}_0$, $\mathcal{T}_1$, and $\mathcal{T}_2$ in the ringdown scenario. Each $h_{2m}$ is a sum of \glspl{QNM}, and the fundamental modes $n=0$ decay most slowly. For a prograde plunge, the modes that co-rotate with the orbit are excited most strongly. These are the regular modes in $h_{2m}$ with $m>0$ and the mirror modes in $h_{2m}$ with $m<0$. Keeping only these fundamental modes in $h_{2\pm2}$ and $h_{2\pm1}$, and using Eq.~\eqref{eq:sm_mirror} for the mirror frequencies, we have
\begin{equation}\label{eq:sm_dominant}
\begin{aligned}
    h_{22}&=\mathcal{C}_{220}^+\e^{-i\omega_{220}^+u},&h_{21}&=\mathcal{C}_{210}^+\e^{-i\omega_{210}^+u},\\
    h_{2,-2}&=\mathcal{C}_{2,-2,0}^-\e^{i\bar\omega_{220}^+u},&h_{2,-1}&=\mathcal{C}_{2,-1,0}^-\e^{i\bar\omega_{210}^+u}.
\end{aligned}
\end{equation}
A regular mode and its mirror decay at the same rate, because $|\e^{-i\omega u}|=|\e^{i\bar\omega u}|=\e^{{\rm Im}\,\omega\,u}$. The norm $\bm{h}^\dagger\bm{h}$ and the two products that enter $\mathcal{T}_1$ are then
\begin{equation}\label{eq:sm_products}
\begin{aligned}
    \bm{h}^\dagger\bm{h}&=\left(|\mathcal{C}_{220}^+|^2+|\mathcal{C}_{2,-2,0}^-|^2\right)\e^{2{\rm Im}\,\omega_{220}^+u},\\
    \bar{h}_{22}h_{21}&=\bar{\mathcal{C}}_{220}^+\mathcal{C}_{210}^+\,\e^{i(\bar\omega_{220}^+-\omega_{210}^+)u},\\
    \bar{h}_{2-1}h_{2,-2}&=\bar{\mathcal{C}}_{2,-1,0}^-\mathcal{C}_{2,-2,0}^-\,\e^{i(\bar\omega_{220}^+-\omega_{210}^+)u}.
\end{aligned}
\end{equation}
Here, we only keep the leading order $|h_{2\pm2}|^2$ in the norm. The two products have exactly the same time dependence, so they combine into a single term in $\mathcal{T}_1$.

With these modes, Eq.~\eqref{eq:sm_bilinear} gives $T_{zz}=4$ up to corrections of order $|h_{2\pm1}/h_{2\pm2}|^2$, so that $\mathcal{T}_0=3$ at the same order. In $\mathcal{T}_1$, the products of Eq.~\eqref{eq:sm_products} are divided by $\bm{h}^\dagger\bm{h}$. Writing $\omega=\omega_{220}^+$, the exponents combine as $i\bar\omega u-2{\rm Im}\,\omega\,u=i\omega u$. The decay of the norm thus cancels the decay of $h_{22}$, and only the time dependence of the ratio $h_{21}/h_{22}$ remains,
\begin{equation}\label{eq:sm_T1_modes}
    \mathcal{T}_1=3\,\frac{\bar{\mathcal{C}}_{220}^+\mathcal{C}_{210}^+-\bar{\mathcal{C}}_{2,-1,0}^-\mathcal{C}_{2,-2,0}^-}{|\mathcal{C}_{220}^+|^2+|\mathcal{C}_{2,-2,0}^-|^2}\,\e^{i(\omega_{220}^+-\omega_{210}^+)u}.
\end{equation}
At first order, Eq.~\eqref{eq:sm_zeta_tensor} gives $\zeta=\mathcal{T}_1/\mathcal{T}_0=\mathcal{T}_1/3$, so that
\begin{equation}\label{eq:sm_zeta_modes}
    \zeta=\frac{\bar{\mathcal{C}}_{220}^+\mathcal{C}_{210}^+-\bar{\mathcal{C}}_{2,-1,0}^-\mathcal{C}_{2,-2,0}^-}{|\mathcal{C}_{220}^+|^2+|\mathcal{C}_{2,-2,0}^-|^2}\,\e^{i(\omega_{220}^+-\omega_{210}^+)u},
\end{equation}
which is exactly Eq.~\eqref{eq:axis_projection}, with $\zeta_0$ equal to the right side at $u=u_{\rm LR}$. Since $\zeta=\sin v_\theta\,\e^{iv_\varphi}$, the phase of $\zeta$ is the azimuth of the axis and its modulus is the tilt, $|\zeta|=\sin v_\theta\simeq v_\theta$ for a small tilt. The real part of $\omega_{220}^+-\omega_{210}^+$ in Eq.~\eqref{eq:sm_zeta_modes} therefore rotates the axis, and its imaginary part changes the tilt,
\begin{equation}\label{eq:sm_rates}
\begin{aligned}
    \dot v_\varphi&=\frac{\diff}{\diff u}\arg\zeta={\rm Re}\,(\omega_{220}^+-\omega_{210}^+),\\
    \frac{\dot v_\theta}{v_\theta}&=\frac{\diff}{\diff u}\ln|\zeta|={\rm Im}\,(\omega_{210}^+-\omega_{220}^+),
\end{aligned}
\end{equation}
which are Eqs.~\eqref{eq:axis_precession} and \eqref{eq:axis_tilt_decay}.

For equatorial orbits, the reflection symmetry about the equatorial plane gives $\mathcal{C}^-_{2,-m,0}=\bar{\mathcal{C}}^+_{2m0}$. The numerator of Eq.~\eqref{eq:sm_zeta_modes} then becomes $\bar{\mathcal{C}}_{220}^+\mathcal{C}_{210}^+-\mathcal{C}_{210}^+\bar{\mathcal{C}}_{220}^+=0$, so $\zeta=0$ and the axis stays along the $z$ axis. For inclined plunges, the main text writes the tilt amplitude as $|\zeta_0|\simeq k(a)\sin\iota$, with the orbital inclination $\iota=\arccos x$. At $a=0$, the background is spherically symmetric, and an inclined orbit is simply an equatorial orbit rotated by $\iota$. Its mode amplitudes are the Wigner rotation of the equatorial ones by $\iota$, so the principal axis, which lies along $z$ for the equatorial orbit, is rotated by the same angle. This gives $v_\theta=\iota$, $|\zeta_0|=\sin\iota$, and $k(0)=1$. For $a\neq0$, the spin breaks this rotational symmetry, and the tilt is reduced, with $k\simeq0.75$, $0.58$, $0.42$, and $0.35$ at $a/M=0.5$, $0.7$, $0.9$, and $0.95$.

In Fig.~\ref{fig:RadiationAxis}, $\zeta/\zeta_0$ does not follow the spiral of Eq.~\eqref{eq:axis_projection} exactly. It oscillates around the spiral and traces a ``flower''. This oscillation comes from the terms in Eq.~\eqref{eq:sm_bilinear} that we omitted during the analysis above. The products of Eq.~\eqref{eq:sm_products} pair two regular modes or two mirror modes, so their phases rotate at the difference of two frequencies. A product of a regular mode and a mirror mode behaves differently. The conjugated regular mode rotates as $\e^{+i{\rm Re}\,\omega u}$, and the mirror mode, whose frequency has a negative real part, rotates in the same direction. Their phases add, so the product oscillates at the sum of the absolute values of their real frequencies. For example, the last term of $\mathcal{T}_2$ contains
\begin{equation}\label{eq:sm_sum_product}
    \bar{h}_{21}h_{2,-1}=\bar{\mathcal{C}}_{210}^+\mathcal{C}_{2,-1,0}^-\,\e^{2i\bar\omega_{210}^+u},
\end{equation}
whose phase rotates at $2\,{\rm Re}\,\omega_{210}^+$. This term enters $\zeta$ through the second term of Eq.~\eqref{eq:sm_zeta_tensor}. Relative to the first term, it carries the factor $(\mathcal{T}_2/\mathcal{T}_0)(\bar{\mathcal{T}}_1/\mathcal{T}_1)$. From Eq.~\eqref{eq:sm_T1_modes}, we know that $\bar{\mathcal{T}}_1/\mathcal{T}_1$ has unit modulus and rotates as $\e^{-2i{\rm Re}(\omega_{220}^+-\omega_{210}^+)u}$. Equation~\eqref{eq:sm_sum_product} therefore modulates $\zeta$ relative to the spiral at the frequency $2\,{\rm Re}\,\omega_{210}^+-2\,{\rm Re}(\omega_{220}^+-\omega_{210}^+)=4\,{\rm Re}\,\omega_{210}^+-2\,{\rm Re}\,\omega_{220}^+$. Some of the terms with $h_{20}$ contribute in the same way. In $\mathcal{T}_1$ and $\mathcal{T}_2$, the regular mode $h_{200}^+$ multiplies the mirror modes and the mirror mode $h_{200}^-$ multiplies the regular modes. These sum-frequency products modulate $\zeta$ at $2\,{\rm Re}\,\omega_{210}^++{\rm Re}\,\omega_{200}^+-{\rm Re}\,\omega_{220}^+$. At $a=0.9M$, the two modulation frequencies correspond to the periods
\begin{equation}\label{eq:sm_flower}
\begin{aligned}
    \frac{2\pi}{4\,{\rm Re}\,\omega_{210}^+-2\,{\rm Re}\,\omega_{220}^+}&\simeq8.7M,\\
    \frac{2\pi}{2\,{\rm Re}\,\omega_{210}^++{\rm Re}\,\omega_{200}^+-{\rm Re}\,\omega_{220}^+}&\simeq8.1M.
\end{aligned}
\end{equation}
The two periods are too close to be resolved within the few petals of the flower. The numerical period, about $8.4M$, lies between them.

\end{document}